\documentclass[11pt]{article}

\usepackage[margin=1in]{geometry}
\usepackage[T1]{fontenc}
\usepackage[utf8]{inputenc}
\usepackage{lmodern}
\usepackage{microtype}
\usepackage{amsmath,amssymb,amsthm}
\usepackage{setspace}
\usepackage{placeins}
\usepackage{booktabs}
\usepackage[round]{natbib}
\usepackage{pgfplots}
\usepackage{pgfplotstable}
\usepgfplotslibrary{groupplots}
\pgfplotsset{compat=1.17}

\pgfplotstableread{
beta pn pc gain
0.000000 0.421959 0.485216 0.012228
0.010000 0.416471 0.484107 0.013796
0.020000 0.410950 0.482983 0.015444
0.030000 0.405393 0.481843 0.017170
0.040000 0.399799 0.480685 0.018974
0.050000 0.394166 0.479511 0.020852
0.060000 0.388494 0.478319 0.022805
0.070000 0.382781 0.477109 0.024830
0.080000 0.377025 0.475880 0.026927
0.090000 0.371225 0.474632 0.029094
0.100000 0.365379 0.473365 0.031331
0.110000 0.359486 0.472077 0.033637
0.120000 0.353544 0.470769 0.036010
0.130000 0.347551 0.469439 0.038451
0.140000 0.341505 0.468087 0.040959
0.150000 0.335406 0.466712 0.043532
0.160000 0.329250 0.465314 0.046170
0.170000 0.323037 0.463892 0.048873
0.180000 0.316765 0.462444 0.051639
0.190000 0.310433 0.460971 0.054469
0.200000 0.304037 0.459471 0.057361
0.210000 0.297578 0.457944 0.060314
0.220000 0.291053 0.456388 0.063327
0.230000 0.284461 0.454803 0.066400
0.240000 0.277800 0.453187 0.069530
0.250000 0.271070 0.451539 0.072717
0.260000 0.264270 0.449858 0.075957
0.270000 0.257399 0.448143 0.079248
0.280000 0.250457 0.446393 0.082588
0.290000 0.243443 0.444605 0.085973
0.300000 0.236358 0.442779 0.089398
0.310000 0.229203 0.440913 0.092858
0.320000 0.221980 0.439005 0.096347
0.330000 0.214692 0.437054 0.099858
0.340000 0.207340 0.435057 0.103381
0.350000 0.199930 0.433012 0.106905
0.360000 0.192467 0.430917 0.110420
0.370000 0.184958 0.428769 0.113909
0.380000 0.177410 0.426567 0.117356
0.390000 0.169834 0.424307 0.120743
0.400000 0.162241 0.421986 0.124046
0.410000 0.154643 0.419600 0.127241
0.420000 0.147058 0.417147 0.130299
0.430000 0.139501 0.414622 0.133189
0.440000 0.131992 0.412022 0.135878
0.450000 0.124552 0.409340 0.138328
0.460000 0.117203 0.406573 0.140502
0.470000 0.109969 0.403715 0.142358
0.480000 0.102876 0.400760 0.143858
0.490000 0.095946 0.397700 0.144961
0.500000 0.089206 0.394529 0.145630
0.510000 0.082678 0.391238 0.145831
0.520000 0.076384 0.387817 0.145536
0.530000 0.070343 0.384257 0.144721
0.540000 0.064570 0.380545 0.143370
0.550000 0.059080 0.376669 0.141475
0.560000 0.053881 0.372614 0.139035
0.570000 0.048979 0.368361 0.136060
0.580000 0.044375 0.363893 0.132563
0.590000 0.040069 0.359187 0.128566
0.600000 0.036057 0.354216 0.124098
0.610000 0.032331 0.348950 0.119191
0.620000 0.028882 0.343355 0.113880
0.630000 0.025701 0.337388 0.108206
0.640000 0.022776 0.331000 0.102208
0.650000 0.020094 0.324129 0.095928
0.660000 0.017642 0.316704 0.089408
0.670000 0.015408 0.308635 0.082691
0.680000 0.013378 0.299809 0.075819
0.690000 0.011540 0.290085 0.068834
0.700000 0.009883 0.279280 0.061783
0.710000 0.008393 0.267154 0.054713
0.720000 0.007062 0.253386 0.047678
0.730000 0.005878 0.237535 0.040740
0.740000 0.004832 0.218989 0.033978
0.750000 0.003915 0.196896 0.027493
0.760000 0.003119 0.170186 0.021430
0.770000 0.002435 0.138119 0.015988
0.780000 0.001857 0.102635 0.011414
0.790000 0.001376 0.070449 0.007868
0.800000 0.000986 0.046647 0.005286
0.810000 0.000677 0.030490 0.003460
0.820000 0.000441 0.019630 0.002191
0.830000 0.000269 0.012303 0.001327
0.840000 0.000152 0.007388 0.000758
0.850000 0.000077 0.004166 0.000400
0.860000 0.000034 0.002147 0.000189
0.870000 0.000013 0.000974 0.000078
0.880000 0.000004 0.000369 0.000026
0.890000 0.000001 0.000107 0.000007
0.900000 0.000000 0.000100 -0.000003
}\datcommitbeta
\pgfplotstableread{
beta vL pL QL vH pH QH piL piH
0.000000 1.000000 0.407830 3.817091 1.000000 0.482478 3.444470 1.000000 1.000000
0.010000 1.003814 0.406959 3.820859 1.000592 0.482384 3.444254 1.003582 1.000523
0.020000 1.007626 0.406089 3.824609 1.001178 0.482289 3.444016 1.007162 1.001040
0.030000 1.011436 0.405217 3.828341 1.001759 0.482196 3.443753 1.010741 1.001551
0.040000 1.015245 0.404346 3.832052 1.002334 0.482103 3.443465 1.014317 1.002057
0.050000 1.019052 0.403473 3.835743 1.002903 0.482010 3.443151 1.017892 1.002556
0.060000 1.022857 0.402600 3.839412 1.003465 0.481919 3.442810 1.021464 1.003050
0.070000 1.026660 0.401727 3.843057 1.004022 0.481828 3.442440 1.025034 1.003536
0.080000 1.030460 0.400853 3.846678 1.004571 0.481738 3.442041 1.028601 1.004016
0.090000 1.034258 0.399979 3.850273 1.005113 0.481649 3.441611 1.032166 1.004488
0.100000 1.038053 0.399103 3.853842 1.005648 0.481561 3.441148 1.035728 1.004953
0.110000 1.041845 0.398228 3.857382 1.006175 0.481473 3.440652 1.039286 1.005411
0.120000 1.045634 0.397351 3.860892 1.006694 0.481387 3.440122 1.042841 1.005860
0.130000 1.049419 0.396474 3.864371 1.007205 0.481301 3.439554 1.046392 1.006300
0.140000 1.053201 0.395596 3.867816 1.007707 0.481217 3.438949 1.049939 1.006732
0.150000 1.056978 0.394717 3.871227 1.008200 0.481133 3.438303 1.053482 1.007154
0.160000 1.060752 0.393838 3.874602 1.008683 0.481051 3.437616 1.057020 1.007566
0.170000 1.064520 0.392958 3.877938 1.009156 0.480970 3.436884 1.060553 1.007968
0.180000 1.068284 0.392076 3.881233 1.009618 0.480890 3.436108 1.064082 1.008360
0.190000 1.072043 0.391194 3.884486 1.010070 0.480812 3.435283 1.067604 1.008740
0.200000 1.075796 0.390311 3.887694 1.010509 0.480734 3.434408 1.071121 1.009109
0.210000 1.079543 0.389427 3.890854 1.010937 0.480659 3.433480 1.074631 1.009465
0.220000 1.083284 0.388541 3.893964 1.011352 0.480584 3.432497 1.078135 1.009809
0.230000 1.087018 0.387655 3.897021 1.011753 0.480512 3.431457 1.081632 1.010139
0.240000 1.090745 0.386767 3.900023 1.012141 0.480440 3.430355 1.085121 1.010455
0.250000 1.094464 0.385878 3.902966 1.012514 0.480371 3.429189 1.088601 1.010755
0.260000 1.098175 0.384988 3.905847 1.012871 0.480304 3.427957 1.092073 1.011040
0.270000 1.101877 0.384096 3.908663 1.013212 0.480238 3.426653 1.095536 1.011309
0.280000 1.105570 0.383203 3.911409 1.013536 0.480174 3.425275 1.098990 1.011560
0.290000 1.109253 0.382308 3.914082 1.013842 0.480113 3.423819 1.102432 1.011793
0.300000 1.112925 0.381412 3.916678 1.014128 0.480054 3.422280 1.105864 1.012006
0.310000 1.116586 0.380513 3.919192 1.014395 0.479997 3.420655 1.109284 1.012200
0.320000 1.120235 0.379613 3.921619 1.014640 0.479943 3.418937 1.112691 1.012371
0.330000 1.123871 0.378710 3.923954 1.014863 0.479891 3.417122 1.116084 1.012520
0.340000 1.127494 0.377806 3.926192 1.015062 0.479843 3.415205 1.119464 1.012645
0.350000 1.131102 0.376899 3.928327 1.015237 0.479797 3.413179 1.122828 1.012745
0.360000 1.134695 0.375989 3.930352 1.015385 0.479754 3.411039 1.126175 1.012818
0.370000 1.138270 0.375077 3.932261 1.015504 0.479715 3.408778 1.129506 1.012862
0.380000 1.141829 0.374162 3.934046 1.015595 0.479680 3.406387 1.132817 1.012877
0.390000 1.145368 0.373244 3.935700 1.015653 0.479648 3.403861 1.136109 1.012859
0.400000 1.148887 0.372322 3.937215 1.015678 0.479620 3.401189 1.139380 1.012808
0.410000 1.152385 0.371397 3.938580 1.015668 0.479597 3.398364 1.142628 1.012721
0.420000 1.155859 0.370469 3.939788 1.015620 0.479578 3.395375 1.145852 1.012595
0.430000 1.159309 0.369536 3.940826 1.015531 0.479565 3.392212 1.149051 1.012429
0.440000 1.162732 0.368599 3.941684 1.015400 0.479556 3.388864 1.152221 1.012219
0.450000 1.166127 0.367657 3.942350 1.015224 0.479553 3.385319 1.155362 1.011963
0.460000 1.169492 0.366710 3.942811 1.014998 0.479557 3.381563 1.158471 1.011658
0.470000 1.172824 0.365757 3.943051 1.014721 0.479567 3.377582 1.161546 1.011300
0.480000 1.176121 0.364799 3.943056 1.014388 0.479583 3.373360 1.164585 1.010886
0.490000 1.179381 0.363834 3.942810 1.013996 0.479608 3.368882 1.167584 1.010412
0.500000 1.182600 0.362862 3.942293 1.013541 0.479640 3.364128 1.170542 1.009874
0.510000 1.185775 0.361883 3.941485 1.013017 0.479681 3.359079 1.173453 1.009266
0.520000 1.188905 0.360895 3.940367 1.012420 0.479732 3.353714 1.176316 1.008585
0.530000 1.191983 0.359898 3.938913 1.011744 0.479793 3.348008 1.179127 1.007823
0.540000 1.195008 0.358892 3.937098 1.010984 0.479864 3.341936 1.181880 1.006977
0.550000 1.197973 0.357875 3.934894 1.010133 0.479948 3.335471 1.184573 1.006038
0.560000 1.200876 0.356846 3.932271 1.009184 0.480045 3.328581 1.187199 1.005000
0.570000 1.203709 0.355805 3.929194 1.008130 0.480156 3.321233 1.189754 1.003854
0.580000 1.206469 0.354750 3.925628 1.006961 0.480282 3.313390 1.192231 1.002593
0.590000 1.209148 0.353679 3.921532 1.005668 0.480426 3.305012 1.194625 1.001207
0.600000 1.211740 0.352591 3.916862 1.004242 0.480588 3.296054 1.196927 0.999686
0.610000 1.214238 0.351485 3.911568 1.002671 0.480770 3.286468 1.199131 0.998017
0.620000 1.216632 0.350358 3.905597 1.000943 0.480974 3.276201 1.201227 0.996190
0.630000 1.218915 0.349208 3.898891 0.999043 0.481203 3.265192 1.203206 0.994189
0.640000 1.221075 0.348033 3.891382 0.996958 0.481459 3.253376 1.205058 0.991999
0.650000 1.223102 0.346830 3.883000 0.994670 0.481745 3.240681 1.206771 0.989604
0.660000 1.224983 0.345595 3.873664 0.992160 0.482064 3.227027 1.208332 0.986985
0.670000 1.226706 0.344325 3.863286 0.989409 0.482420 3.212326 1.209728 0.984122
0.680000 1.228255 0.343015 3.851768 0.986394 0.482817 3.196478 1.210942 0.980990
0.690000 1.229612 0.341661 3.839000 0.983090 0.483261 3.179376 1.211957 0.977566
0.700000 1.230761 0.340257 3.824862 0.979470 0.483756 3.160898 1.212753 0.973821
0.710000 1.231680 0.338796 3.809219 0.975501 0.484310 3.140909 1.213310 0.969724
0.720000 1.232347 0.337270 3.791924 0.971150 0.484929 3.119261 1.213604 0.965239
0.730000 1.232736 0.335671 3.772809 0.966380 0.485623 3.095786 1.213609 0.960329
0.740000 1.232820 0.333988 3.751691 0.961147 0.486402 3.070301 1.213294 0.954950
0.750000 1.232567 0.332209 3.728365 0.955405 0.487278 3.042601 1.212629 0.949056
0.760000 1.231943 0.330318 3.702605 0.949102 0.488265 3.012458 1.211577 0.942593
0.770000 1.230911 0.328298 3.674159 0.942181 0.489380 2.979620 1.210098 0.935504
0.780000 1.229428 0.326128 3.642751 0.934578 0.490645 2.943808 1.208149 0.927723
0.790000 1.227449 0.323782 3.608074 0.926224 0.492082 2.904716 1.205683 0.919181
0.800000 1.224924 0.321229 3.569794 0.917043 0.493722 2.862006 1.202647 0.909800
0.810000 1.221799 0.318432 3.527543 0.906951 0.495602 2.815309 1.198985 0.899496
0.820000 1.218016 0.315342 3.480926 0.895860 0.497765 2.764226 1.194636 0.888179
0.830000 1.213513 0.311902 3.429516 0.883673 0.500268 2.708325 1.189535 0.875749
0.840000 1.208226 0.308037 3.372861 0.870289 0.503181 2.647150 1.183615 0.862106
0.850000 1.202089 0.303654 3.310490 0.855605 0.506591 2.580220 1.176807 0.847143
0.860000 1.195038 0.298633 3.241921 0.839514 0.510614 2.507044 1.169043 0.830753
0.870000 1.187011 0.292816 3.166677 0.821917 0.515397 2.427131 1.160259 0.812831
0.880000 1.177959 0.285996 3.084310 0.802718 0.521138 2.340010 1.150402 0.793283
0.890000 1.167846 0.277894 2.994427 0.781843 0.528104 2.245259 1.139433 0.772028
0.900000 1.156664 0.268129 2.896735 0.759244 0.536663 2.142542 1.127342 0.749017
0.910000 1.144445 0.256165 2.791095 0.734916 0.547337 2.031654 1.114160 0.724240
0.920000 1.131288 0.241242 2.677606 0.708920 0.560889 1.912587 1.099985 0.697754
0.930000 1.117391 0.222250 2.556715 0.681412 0.578471 1.785615 1.085018 0.669708
0.940000 1.103120 0.197552 2.429401 0.652696 0.601902 1.651419 1.069633 0.640395
0.950000 1.089133 0.164777 2.297512 0.623305 0.634192 1.511299 1.054506 0.610334
}\datshare
\pgfplotstableread{
beta v vH eH Y YH eMH
0.000000 1.000000 1.036079 0.919428 1.000000 1.041882 0.883102
0.010000 1.003814 1.039248 0.918724 1.009790 1.051108 0.882862
0.020000 1.007626 1.042414 0.918008 1.019570 1.060318 0.882614
0.030000 1.011436 1.045577 0.917279 1.029338 1.069513 0.882360
0.040000 1.015245 1.048737 0.916537 1.039095 1.078690 0.882097
0.050000 1.019052 1.051894 0.915782 1.048841 1.087850 0.881826
0.060000 1.022857 1.055046 0.915013 1.058573 1.096991 0.881547
0.070000 1.026660 1.058195 0.914229 1.068293 1.106113 0.881259
0.080000 1.030460 1.061340 0.913431 1.078000 1.115216 0.880962
0.090000 1.034258 1.064481 0.912618 1.087692 1.124298 0.880655
0.100000 1.038053 1.067617 0.911788 1.097369 1.133358 0.880338
0.110000 1.041845 1.070748 0.910943 1.107031 1.142395 0.880011
0.120000 1.045634 1.073874 0.910081 1.116677 1.151409 0.879673
0.130000 1.049419 1.076995 0.909202 1.126306 1.160398 0.879324
0.140000 1.053201 1.080110 0.908305 1.135918 1.169362 0.878963
0.150000 1.056978 1.083218 0.907389 1.145511 1.178299 0.878590
0.160000 1.060752 1.086320 0.906454 1.155084 1.187208 0.878204
0.170000 1.064520 1.089415 0.905500 1.164637 1.196087 0.877804
0.180000 1.068284 1.092503 0.904524 1.174169 1.204936 0.877390
0.190000 1.072043 1.095583 0.903528 1.183678 1.213753 0.876962
0.200000 1.075796 1.098655 0.902509 1.193164 1.222535 0.876517
0.210000 1.079543 1.101718 0.901467 1.202625 1.231283 0.876057
0.220000 1.083284 1.104772 0.900401 1.212060 1.239993 0.875580
0.230000 1.087018 1.107816 0.899310 1.221468 1.248665 0.875084
0.240000 1.090745 1.110849 0.898193 1.230847 1.257296 0.874570
0.250000 1.094464 1.113872 0.897048 1.240196 1.265884 0.874036
0.260000 1.098175 1.116882 0.895876 1.249513 1.274427 0.873482
0.270000 1.101877 1.119880 0.894673 1.258797 1.282922 0.872905
0.280000 1.105570 1.122865 0.893440 1.268045 1.291368 0.872306
0.290000 1.109253 1.125835 0.892174 1.277256 1.299761 0.871682
0.300000 1.112925 1.128791 0.890875 1.286427 1.308099 0.871033
0.310000 1.116586 1.131730 0.889539 1.295557 1.316378 0.870357
0.320000 1.120235 1.134653 0.888167 1.304643 1.324596 0.869653
0.330000 1.123871 1.137557 0.886755 1.313682 1.332749 0.868919
0.340000 1.127494 1.140442 0.885302 1.322672 1.340834 0.868153
0.350000 1.131102 1.143306 0.883806 1.331609 1.348846 0.867354
0.360000 1.134695 1.146149 0.882264 1.340491 1.356781 0.866519
0.370000 1.138270 1.148968 0.880675 1.349315 1.364635 0.865647
0.380000 1.141829 1.151762 0.879034 1.358076 1.372403 0.864736
0.390000 1.145368 1.154530 0.877341 1.366770 1.380080 0.863782
0.400000 1.148887 1.157269 0.875590 1.375394 1.387659 0.862783
0.410000 1.152385 1.159979 0.873781 1.383943 1.395137 0.861737
0.420000 1.155859 1.162656 0.871907 1.392412 1.402504 0.860641
0.430000 1.159309 1.165298 0.869967 1.400796 1.409756 0.859491
0.440000 1.162732 1.167903 0.867956 1.409088 1.416884 0.858283
0.450000 1.166127 1.170469 0.865869 1.417284 1.423880 0.857015
0.460000 1.169492 1.172993 0.863701 1.425376 1.430735 0.855682
0.470000 1.172824 1.175471 0.861448 1.433356 1.437440 0.854280
0.480000 1.176121 1.177901 0.859104 1.441218 1.443985 0.852803
0.490000 1.179381 1.180278 0.856663 1.448951 1.450359 0.851247
0.500000 1.182600 1.182600 0.854117 1.456548 1.456548 0.849606
0.510000 1.185775 1.184861 0.851460 1.463998 1.462541 0.847875
0.520000 1.188905 1.187057 0.848684 1.471290 1.468323 0.846045
0.530000 1.191983 1.189184 0.845780 1.478411 1.473877 0.844110
0.540000 1.195008 1.191236 0.842739 1.485349 1.479188 0.842063
0.550000 1.197973 1.193207 0.839550 1.492088 1.484237 0.839894
0.560000 1.200876 1.195091 0.836202 1.498614 1.489003 0.837594
0.570000 1.203709 1.196880 0.832683 1.504909 1.493464 0.835153
0.580000 1.206469 1.198568 0.828979 1.510953 1.497595 0.832559
0.590000 1.209148 1.200145 0.825075 1.516726 1.501370 0.829800
0.600000 1.211740 1.201603 0.820954 1.522204 1.504760 0.826862
0.610000 1.214238 1.202932 0.816599 1.527363 1.507731 0.823730
0.620000 1.216632 1.204120 0.811989 1.532173 1.510249 0.820387
0.630000 1.218915 1.205156 0.807101 1.536603 1.512274 0.816816
0.640000 1.221075 1.206027 0.801912 1.540620 1.513762 0.812996
0.650000 1.223102 1.206718 0.796393 1.544185 1.514666 0.808904
0.660000 1.224983 1.207212 0.790514 1.547256 1.514932 0.804516
0.670000 1.226706 1.207493 0.784242 1.549786 1.514503 0.799805
0.680000 1.228255 1.207540 0.777537 1.551722 1.513311 0.794739
0.690000 1.229612 1.207333 0.770359 1.553006 1.511286 0.789286
0.700000 1.230761 1.206847 0.762660 1.553574 1.508346 0.783407
0.710000 1.231680 1.206058 0.754387 1.553355 1.504403 0.777062
0.720000 1.232347 1.204936 0.745480 1.552267 1.499356 0.770203
0.730000 1.232736 1.203449 0.735874 1.550221 1.493096 0.762780
0.740000 1.232820 1.201565 0.725494 1.547118 1.485499 0.754734
0.750000 1.232567 1.199244 0.714256 1.542846 1.476427 0.746003
0.760000 1.231943 1.196445 0.702065 1.537282 1.465730 0.736515
0.770000 1.230911 1.193125 0.688815 1.530289 1.453238 0.726192
0.780000 1.229428 1.189234 0.674386 1.521714 1.438763 0.714948
0.790000 1.227449 1.184723 0.658643 1.511387 1.422097 0.702685
0.800000 1.224924 1.179535 0.641432 1.499124 1.403013 0.689299
0.810000 1.221799 1.173615 0.622582 1.484720 1.381256 0.674674
0.820000 1.218016 1.166907 0.601896 1.467951 1.356553 0.658684
0.830000 1.213513 1.159354 0.579155 1.448576 1.328604 0.641192
0.840000 1.208226 1.150906 0.554110 1.426338 1.297085 0.622053
0.850000 1.202089 1.141524 0.526479 1.400964 1.261652 0.601113
0.860000 1.195038 1.131185 0.495946 1.372172 1.221943 0.578212
0.870000 1.187011 1.119899 0.462152 1.339677 1.177583 0.553188
0.880000 1.177959 1.107722 0.424702 1.303203 1.128195 0.525881
0.890000 1.167846 1.094790 0.383166 1.262498 1.073408 0.496140
0.900000 1.156664 1.081355 0.337108 1.217351 1.012877 0.463832
0.910000 1.144445 1.067864 0.286178 1.167622 0.946300 0.428851
0.920000 1.131288 1.055049 0.230349 1.113277 0.873441 0.391131
0.930000 1.117391 1.044059 0.170511 1.054434 0.794161 0.350659
0.940000 1.103120 1.036514 0.109733 0.991426 0.708440 0.307486
0.950000 1.089133 1.034182 0.055009 0.924892 0.616413 0.261735
}\datsharehc
\pgfplotstableread{
beta Y p Q
0.000000 1.000000 0.355300 4.101631
0.010000 1.009790 0.355314 4.100702
0.020000 1.019570 0.355328 4.099744
0.030000 1.029338 0.355343 4.098757
0.040000 1.039095 0.355359 4.097740
0.050000 1.048841 0.355375 4.096692
0.060000 1.058573 0.355391 4.095612
0.070000 1.068293 0.355408 4.094497
0.080000 1.078000 0.355425 4.093347
0.090000 1.087692 0.355443 4.092160
0.100000 1.097369 0.355462 4.090935
0.110000 1.107031 0.355481 4.089670
0.120000 1.116677 0.355501 4.088362
0.130000 1.126306 0.355522 4.087011
0.140000 1.135918 0.355543 4.085615
0.150000 1.145511 0.355565 4.084170
0.160000 1.155084 0.355588 4.082676
0.170000 1.164637 0.355611 4.081129
0.180000 1.174169 0.355636 4.079528
0.190000 1.183678 0.355661 4.077869
0.200000 1.193164 0.355688 4.076151
0.210000 1.202625 0.355715 4.074369
0.220000 1.212060 0.355743 4.072522
0.230000 1.221468 0.355773 4.070605
0.240000 1.230847 0.355803 4.068616
0.250000 1.240196 0.355835 4.066551
0.260000 1.249513 0.355868 4.064405
0.270000 1.258797 0.355903 4.062175
0.280000 1.268045 0.355938 4.059856
0.290000 1.277256 0.355976 4.057443
0.300000 1.286427 0.356015 4.054932
0.310000 1.295557 0.356055 4.052317
0.320000 1.304643 0.356098 4.049593
0.330000 1.313682 0.356142 4.046752
0.340000 1.322672 0.356188 4.043790
0.350000 1.331609 0.356236 4.040698
0.360000 1.340491 0.356287 4.037469
0.370000 1.349315 0.356340 4.034095
0.380000 1.358076 0.356395 4.030568
0.390000 1.366770 0.356453 4.026878
0.400000 1.375394 0.356514 4.023016
0.410000 1.383943 0.356578 4.018970
0.420000 1.392412 0.356646 4.014729
0.430000 1.400796 0.356716 4.010280
0.440000 1.409088 0.356791 4.005611
0.450000 1.417284 0.356869 4.000706
0.460000 1.425376 0.356952 3.995550
0.470000 1.433356 0.357039 3.990126
0.480000 1.441218 0.357131 3.984416
0.490000 1.448951 0.357228 3.978398
0.500000 1.456548 0.357332 3.972053
0.510000 1.463998 0.357441 3.965355
0.520000 1.471290 0.357557 3.958280
0.530000 1.478411 0.357679 3.950800
0.540000 1.485349 0.357810 3.942883
0.550000 1.492088 0.357949 3.934497
0.560000 1.498614 0.358098 3.925605
0.570000 1.504909 0.358256 3.916167
0.580000 1.510953 0.358425 3.906140
0.590000 1.516726 0.358606 3.895474
0.600000 1.522204 0.358800 3.884118
0.610000 1.527363 0.359008 3.872014
0.620000 1.532173 0.359232 3.859097
0.630000 1.536603 0.359473 3.845296
0.640000 1.540620 0.359733 3.830535
0.650000 1.544185 0.360015 3.814726
0.660000 1.547256 0.360319 3.797775
0.670000 1.549786 0.360650 3.779576
0.680000 1.551722 0.361009 3.760012
0.690000 1.553006 0.361401 3.738954
0.700000 1.553574 0.361829 3.716257
0.710000 1.553355 0.362298 3.691761
0.720000 1.552267 0.362813 3.665289
0.730000 1.550221 0.363381 3.636643
0.740000 1.547118 0.364008 3.605604
0.750000 1.542846 0.364702 3.571928
0.760000 1.537282 0.365475 3.535345
0.770000 1.530289 0.366336 3.495556
0.780000 1.521714 0.367302 3.452229
0.790000 1.511387 0.368387 3.405000
0.800000 1.499124 0.369613 3.353469
0.810000 1.484720 0.371005 3.297200
0.820000 1.467951 0.372592 3.235717
0.830000 1.448576 0.374412 3.168512
0.840000 1.426338 0.376512 3.095045
0.850000 1.400964 0.378950 3.014749
0.860000 1.372172 0.381803 2.927045
0.870000 1.339677 0.385166 2.831359
0.880000 1.303203 0.389168 2.727142
0.890000 1.262498 0.393977 2.613905
0.900000 1.217351 0.399826 2.491265
0.910000 1.167622 0.407035 2.358998
0.920000 1.113277 0.416065 2.217115
0.930000 1.054434 0.427593 2.065956
0.940000 0.991426 0.442664 1.906319
0.950000 0.924892 0.462957 1.739642
}\datsharemult
\pgfplotstableread{
beta Q
0.475246 3.943084
}\datsharepeak
\pgfplotstableread{
t piG QG rG piL QL rL
-3.000000 2.255224 3.942293 0.362862 2.255224 3.942293 0.362862
-2.000000 2.255224 3.942293 0.362862 2.255224 3.942293 0.362862
-1.000000 2.255224 3.942293 0.362862 2.255224 3.942293 0.362862
0.000000 2.397722 3.999966 0.348471 2.549889 3.911406 0.370802
1.000000 2.332674 3.824862 0.337485 2.151621 2.896735 0.243162
2.000000 2.337871 3.824862 0.341203 2.177456 2.896735 0.274994
3.000000 2.336102 3.824862 0.339935 2.170529 2.896735 0.266300
4.000000 2.336704 3.824862 0.340366 2.172386 2.896735 0.268620
5.000000 2.336499 3.824862 0.340219 2.171888 2.896735 0.267997
6.000000 2.336569 3.824862 0.340269 2.172022 2.896735 0.268164
7.000000 2.336545 3.824862 0.340252 2.171986 2.896735 0.268119
8.000000 2.336553 3.824862 0.340258 2.171996 2.896735 0.268131
}\dattransition
\pgfplotstableread{
t piG QG eG rG piL QL eL rL
-3.000000 2.255224 3.942293 0.854117 0.362862 2.255224 3.942293 0.854117 0.362862
-2.000000 2.255224 3.942293 0.854117 0.362862 2.255224 3.942293 0.854117 0.362862
-1.000000 2.255224 3.942293 0.854117 0.362862 2.255224 3.942293 0.854117 0.362862
0.000000 2.379675 3.971278 0.762660 0.355559 2.515060 3.822415 0.337108 0.394627
1.000000 2.280718 3.770078 0.762660 0.325850 1.999463 2.679088 0.337108 0.159534
2.000000 2.294346 3.770078 0.762660 0.335602 2.030111 2.679088 0.337108 0.198293
3.000000 2.289806 3.770078 0.762660 0.332337 2.024230 2.679088 0.337108 0.190656
4.000000 2.291318 3.770078 0.762660 0.333423 2.025359 2.679088 0.337108 0.192114
5.000000 2.290814 3.770078 0.762660 0.333061 2.025142 2.679088 0.337108 0.191834
6.000000 2.290982 3.770078 0.762660 0.333182 2.025184 2.679088 0.337108 0.191888
7.000000 2.290926 3.770078 0.762660 0.333141 2.025176 2.679088 0.337108 0.191877
8.000000 2.290945 3.770078 0.762660 0.333155 2.025177 2.679088 0.337108 0.191879
}\dattransitionhc
\usepackage{xurl}
\usepackage[colorlinks=true,allcolors=blue!50!black]{hyperref}

\newtheorem{proposition}{Proposition}
\newtheorem{lemma}{Lemma}

\theoremstyle{definition}

\theoremstyle{remark}
\newtheorem{remark}{Remark}

\newcommand{\E}{\mathbb{E}}
\newcommand{\thb}{\bar{\theta}}
\newcommand{\that}{\hat{\theta}}

\title{Artificial Intelligence, Screening, and the Promotion Pipeline}
\author{Benson Tsz Kin Leung\thanks{Hong Kong Baptist University. Email: \href{mailto:btkleung@hkbu.edu.hk}{\texttt{btkleung@hkbu.edu.hk}}, \href{mailto:ltkbenson@gmail.com}{\texttt{ltkbenson@gmail.com}}.}}
\date{November 2026}

\begin{document}
\maketitle

\begin{abstract}
\noindent Junior positions do two things for an organization: they produce output, and they reveal who should be promoted. Generative AI raises the productivity of junior workers, more so for less able workers, so that their performance says less about their talent. We develop a model of a two-tier firm to study how an organization should respond when its junior workers become more productive but harder to tell apart. We obtain four main findings. First, AI raises the value of the firm only if the productivity gain exceeds the cost of selecting managers less well, so that the firm may want AI to do part of the job but not all of it. Second, the effect on the shape of the hierarchy depends on the organization: in process-driven organizations AI calls for a more bottom-heavy structure, whereas in talent-driven organizations it calls for a more bottom-heavy structure at low levels of use but a more top-heavy one at high levels. Third, AI is more likely to lower the quality of managers in organizations where managerial talent matters most. Fourth, short-run effects can be misleading: profit always rises when the use of AI increases, even when it falls in the long run, and a firm can become more top-heavy before it becomes more bottom-heavy. AI also weakens workers' incentives to invest in their own skills. These results have implications for junior hiring, performance assessment, the design of hierarchies, and the evaluation of AI adoption.

\end{abstract}

\newpage

\section{Introduction}

In 2025 an internal presentation showed that PwC planned to cut its entry-level hiring in the United States by about a third, and the firm pointed to technological change \citep{shibu2025pwc}. In the same month the chief executive of Amazon Web Services called replacing junior staff with AI ``the dumbest thing I've ever heard'' \citep{sharwood2025aws}, and in 2026 IBM said that it would triple its entry-level hiring \citep{fore2026ibm}. These firms face the same technology and reach opposite conclusions about the same jobs. Their arguments point to what junior workers produce and what they learn. This paper focuses on something else that junior positions do, and that AI changes: they serve as a screening device that shows the firm who should be promoted.

Generative AI makes that harder. A growing body of evidence shows that it raises the productivity of workers in entry-level and operational jobs, and that it does so unevenly: the largest gains accrue to the least experienced and least able workers, so that differences in performance are compressed \citep{brynjolfsson2025generative,noy2023experimental,dellacqua2023navigating}. If AI makes a mediocre analyst's work look more like a brilliant analyst's work, then the analysts' work says less about who should become a partner. The concern is not hypothetical. In a recent survey of about 9,700 workers by an AI vendor, about half of the respondents said that AI had made them appear more experienced than they are, and one in five said that AI-assisted work had contributed to a promotion \citep{mealha2026workers}. The same technology that improves production in the lower tier of an organization degrades its role as a screening device.

How should an organization respond? We ask four questions. When junior workers become more productive but harder to tell apart, does AI increase or decrease the value of the firm and its profit? How should the firm change its organizational structure? What happens to the quality of the managers whom it promotes? And what are the short-run and long-run effects of adoption?

To answer these questions we study an overlapping-generations model in which a firm allocates a fixed number of positions between a lower tier of workers and an upper tier of managers. The two tiers can be read as analysts and managers in a corporation, or as associates and partners in a professional service firm. Workers spend one period in the lower tier and are then either promoted or leave, so that the lower tier is the firm's only pipeline. A worker's ability is unknown, and the firm learns about it from the worker's output in the lower tier. AI raises the level of that output and makes it depend less on the worker's ability. It therefore affects the firm's decisions and its profit through two channels: a \emph{production channel}, because the average worker produces more, and a \emph{screening channel}, because the firm's assessments of its workers become more alike.

Our analysis yields four main findings. First, a junior position is worth more than what its holder produces, because it also gives the firm information about whom to promote. AI can therefore lower the value of the firm even though it makes workers more productive. The firm promotes a worker when her expected ability exceeds a fixed standard, and at the optimum a manager at that standard produces exactly what a junior position is worth: the worker's output plus the value of the option to promote her if she turns out to be good (Proposition~\ref{prop:standard}). AI raises the first part and lowers the second. It thus raises the value of the firm only if the gain in output exceeds the cost of selecting managers less well, and it raises long-run profit only under a stricter condition (Proposition~\ref{prop:value}). Because the loss of screening grows with the share of the work that AI does, the firm may want AI to do part of the job but not all of it.

Second, whether AI leads to more or fewer managers per worker depends on the kind of organization the firm is (Proposition~\ref{prop:shape}). In \emph{process-driven} organizations, where results at the top depend little on who holds the position, AI makes the hierarchy more bottom-heavy at every level of use. In \emph{talent-driven} organizations, where results at the top depend heavily on the talent of whoever holds the position, AI typically makes the hierarchy more bottom-heavy at low levels of use and more top-heavy at high levels of use. This offers a way to reconcile two bodies of evidence that point in opposite directions. Some studies find flatter organizations and wider spans of control after the adoption of AI \citep{babina2023firm,ewens2025corporate}, whereas others find fewer junior employees relative to senior ones \citep{brynjolfsson2025canaries,hosseini2025seniority}.

Third, AI is more likely to reduce the quality of managers in talent-driven organizations, where managerial talent matters most. Weaker screening always lowers the average ability of those who are promoted. AI therefore raises the quality of managers only when the gain in worker output is large enough to make the firm much more selective (Proposition~\ref{prop:quality}), and the gain that is needed is larger in talent-driven organizations.

Fourth, what is observed in the first years of adoption can be misleading (Section~\ref{sec:adoption}). The gain in output arrives at once, but the managers of the first years were selected before AI changed the work of junior employees, so that the loss of screening arrives one promotion cycle later. Profit therefore always rises at first, even when AI lowers it in the long run. The shape of the organization can also reverse: a firm can become more top-heavy while it adjusts to AI and more bottom-heavy afterward. The fall in junior employment in the first years of generative AI may thus describe a transition and not a long-term outcome.

We also show that AI typically weakens the incentive of workers to invest in their own skills, because promotion responds less to their ability (Section~\ref{sec:hc}). A cohort that works with more AI is then less able as well as less precisely screened, which adds to the cost of AI for the firm. %

These results have important implications for the design of organizations in the age of AI. A decision about junior headcount should count what junior positions reveal as well as what they produce: a firm that cuts entry-level hiring because AI can do the work may be giving up the information on which its promotions depend. That information is not fixed, however. Firms can protect it by assessing workers in ways that AI does not mask, such as unassisted assignments and direct observation, or they can rebuild junior work around the tasks that reveal the abilities needed at the top. Wider spans of control are the right response to AI in some organizations and the wrong one in others, depending on how much results at the top depend on talent. The adoption of AI should not be judged by its first results, because its effects can reverse in the long run. Finally, because workers invest less in their skills when their performance says less about them, clear and stable promotion policies matter more where AI makes promotions scarce. Section~\ref{sec:managerial} develops these implications and illustrates them with recent cases.

The rest of the paper is organized as follows. Section~\ref{sec:lit} reviews the related literature. Section~\ref{sec:model} presents the model, and Section~\ref{sec:add} characterizes the promotion standard and how AI changes the shape of the organization, the quality of its managers and its value. Section~\ref{sec:adoption} studies the transition to a higher share of AI, and Section~\ref{sec:hc} lets workers invest in their ability. Section~\ref{sec:discussion} discusses extensions, Section~\ref{sec:managerial} draws out the implications for managers, and Section~\ref{sec:conclusion} concludes. Proofs are in Appendix~\ref{sec:proofs}. The online appendices contain the case of complementary tiers and the formal results on the transition and on human capital.

\section{Related Literature}\label{sec:lit}

Beyond the evidence discussed in the introduction, the paper relates to three literatures: on AI in hierarchies, on how AI affects signals of ability, and on promotion.

This paper contributes to the theoretical literature studying AI in hierarchies. \citet{ide2025artificial} introduce AI agents into the knowledge hierarchies of \citet{garicano2000hierarchies} and \citet{garicano2006organization} and study how AI reallocates humans between routine work and problem solving, and \citet{xu2025generative} study how generative AI changes the span of control in such a hierarchy. Several papers ask what happens to the supply of future senior workers when AI takes over entry-level work: \citet{garicano2025training}, \citet{ide2025automation} and \citet{afrouzi2026automation} study how automation affects training, careers and the transmission of knowledge from senior to junior workers.

The closest paper is \citet{friebel2026pyramids}. Like us, they start from the observation that junior positions serve two purposes, they treat the ratio of juniors to seniors as a choice of the firm, and they trace the dynamics of the hierarchy after an AI shock. In their model workers are identical, and a junior becomes a senior with an exogenous probability by performing tasks, so that the second purpose of junior positions is training. They find that AI changes the long-run shape of the hierarchy only if it changes the speed of learning; a productivity shock leaves the shape unchanged and reduces junior hiring only during the transition. In our model workers differ in ability and promotion is selective, so that the second purpose of junior positions is screening. AI then changes the shape of the hierarchy permanently, through what the firm learns about its workers, and it changes the quality of managers. In short, in the existing papers the lower tier matters for the future because juniors \emph{learn} there. In ours it matters because the firm learns \emph{about} juniors there. The two channels are complementary, and we abstract from the first to isolate the second.

A second literature studies how AI affects the informativeness of signals of ability. \citet{galdin2025making} and \citet{cui2025signaling} show that written job applications became less informative about workers after the arrival of large language models, and \citet{cowgill2026cheapen} study how generative AI affects the accuracy of screening by employers and investors. On the theory side, \citet{qiu2026performance} study a contest in which agents divide effort between a creative input that is complementary to their ability and a mechanistic input that AI augments, and show that screening on performance breaks down when AI crowds out the former. \citet{cetemen2026market} study a signaling model in which early-career output both reveals ability and builds skill, and show that the possibility of buying AI output can lead workers to underinvest in skill. \citet{chen2026levels} conjecture that compressed performance weakens screening. These papers consider hiring, a single contest, or a competitive labor market. We take the loss of informativeness as given, in a reduced form suggested by the evidence, and study its consequences inside an organization: for who is promoted, for how positions are divided between tiers, and for the value of the firm over time.

Finally, the model builds on the literature on job assignment and promotion in which performance in one job is informative about ability in another \citep{waldman1984job,gibbons1999theory,fairburn2001performance,lazear2004peter,benson2019promotions}, and on the view that entry-level work and up-or-out rules are devices for identifying talent \citep{barlevy2019allocating}. In the extension to human capital it builds on the literature on promotions as incentives \citep{lazear1981rank,prendergast1993role,ke2018managing} and on career concerns \citep{holmstrom1999managerial}. %

\section{Model}\label{sec:model}

\paragraph{Firm and workers.} Time is discrete, $t=0,1,2,\dots$. A firm has a unit measure of positions that it allocates between workers in the lower tier and managers in the upper tier. Workers live for two periods, and in each period the firm hires young workers into the lower tier. A worker's ability $\theta$ is drawn from $N(\mu,\sigma_\theta^2)$ with $\mu>0$, independently across workers, and is unknown to everyone, including the worker.\footnote{That workers do not know their own ability matters only in Section~\ref{sec:hc}, where they invest in it.}

\paragraph{Lower tier.} Young workers are employed in the lower tier. A young worker of ability $\theta$ produces
\begin{equation}\label{eq:output}
y=\beta a+(1-\beta)\theta+\varepsilon,\qquad \varepsilon\sim N(0,\sigma_\varepsilon^2),
\end{equation}
where $\sigma_\varepsilon>0$ and $\varepsilon$ is independent of $\theta$ and across workers. Output is a weighted average of two contributions. The technology with which the worker is equipped delivers $a$ on its own, and $\beta\in[0,1)$ is the share of output that it accounts for. The remaining share of output depends on the worker's ability. We assume $a>\mu$: the technology performs better than the average worker would without it. Let $A\equiv\beta a+(1-\beta)\mu$ denote the output of an average worker in the lower tier.

\paragraph{AI.} We model AI according to the following evidence. In customer support, professional writing and consulting, the gains from generative AI are largest for the least experienced and lowest-performing workers and small for the best \citep{brynjolfsson2025generative,noy2023experimental,dellacqua2023navigating}. Accordingly, in our model, we call an increase in $\beta$ an \emph{AI improvement}. An increase in $\beta$ changes the expected output of a worker of ability $\theta$ in proportion to $a-\theta$. It raises the output of every worker whose ability is below $a$, and the improvement increases when the worker is less able; only workers more able than the technology itself produce less.\footnote{Section~\ref{sec:discussion} discusses an alternative specification in which AI acts as a floor on performance.} It also raises the output of the average worker.  %

\paragraph{Upper tier and promotion.} At the end of each period the firm observes the output of each young worker. At the start of the next period it decides which workers from the previous cohort to promote to the upper tier. Old workers who are not promoted leave the firm (up-or-out). Let $p_t\in[0,1]$ denote the proportion promoted. A manager of ability $\theta$ produces $\gamma\theta$, where $\gamma>0$ measures how much the firm's results depend on the ability of its managers. We call an organization with a high $\gamma$ \emph{talent-driven} and one with a low $\gamma$ \emph{process-driven}. The upper tier is not affected by AI. This is a simplification, but it reflects where the effects of generative AI have so far been found. \citet{brynjolfsson2025generative} find little effect on the most experienced and skilled workers, \citet{dellacqua2023navigating} find that AI lowers performance on a task that lies outside its capabilities, and the decline in employment in exposed occupations and adopting firms is concentrated among junior workers \citep{brynjolfsson2025canaries,hosseini2025seniority}. Section~\ref{sec:discussion} discusses what changes when AI also affects the upper tier.

\paragraph{Capacity.} Headcount cannot exceed capacity: in every period, the young workers hired and the managers promoted from the previous cohort together fill at most the unit measure of positions. The promotion rate is thus both the probability that a worker is promoted and, in a steady state, the ratio of managers to workers.

\paragraph{Aggregation.} Let $L$ and $M$ denote the total output of the lower and upper tiers in a period. The firm's output is additive, $Y=L+M$. Online Appendix~\ref{sec:mult} studies the multiplicative case $Y=LM$, in which the tiers are complements, and Section~\ref{sec:cs} summarizes its results. All output is measured net of wages, which we normalize to zero, so that the firm's profit in a period is its output $Y$. The firm discounts the future with factor $\delta\in(0,1)$.

\subsection{Preliminary result on screening}\label{sec:screening}

Observing output~\eqref{eq:output} is equivalent to observing $\theta+\varepsilon/(1-\beta)$, a signal of ability whose noise is scaled up when $\beta$ rises. Let $\that\equiv\E[\theta\mid y]$ denote the firm's posterior mean, let $\phi$ and $\Phi$ denote the standard normal density and distribution function, and let $z_p\equiv\Phi^{-1}(1-p)$ be the z-score that a fraction $p$ of a standard normal population exceeds. The following lemma describes how screening in the lower tier determines the average ability of the upper tier.

\begin{lemma}[Screening]\label{lem:screening}
Across workers of a cohort, $\that\sim N(\mu,\tau^2)$, where
\begin{equation}\label{eq:tau}
\tau=\frac{(1-\beta)\sigma_\theta^2}{\sqrt{(1-\beta)^2\sigma_\theta^2+\sigma_\varepsilon^2}}\in(0,\sigma_\theta)
\end{equation}
is strictly decreasing in $\beta$. If the firm promotes the fraction $p$ of a cohort with the highest posterior means, the average ability of those promoted is
\begin{equation}\label{eq:Q}
	Q(p,\tau)=\mu+\tau\,\frac{\phi(z_p)}{p}.
\end{equation}
The total ability of those promoted, $pQ$, is strictly concave in $p$, and the expected ability of the marginal manager equals $\mu+\tau z_p$. 
\end{lemma}

We call $\tau$ the \emph{precision of screening}, which ranges from $0$ to $\sigma_\theta$. It is the standard deviation of posterior means across workers: when $\tau$ is close to zero all workers look alike, and when $\tau=\sigma_\theta$ ability is perfectly observed. Thus a higher $\tau$ represents better screening. Expression~\eqref{eq:Q} decomposes the average ability of managers into a \emph{quantity} component $\mu$, which is what the firm would obtain by promoting at random, and a \emph{selection} component $\tau\phi(z_p)/p$, which is proportional to the precision of screening and is larger the more selective the firm is. In total, selection adds $\tau\phi(z_p)$ to the ability of those promoted, which is largest when half of the cohort is promoted. The derivative of $pQ$ with respect to $p$ equals $\mu+\tau z_p$ and is the expected ability of the marginal manager. It increases in $\tau$ if and only if the firm is selective enough that $z_p>0$, that is, if it promotes fewer than half of the cohort.

Since all the objectives we consider are increasing in the total ability of managers, promoting the workers with the highest posterior means is optimal, and we restrict attention to such threshold policies. By Lemma~\ref{lem:screening}, technology matters to the firm only through the pair $(A,\tau)$. An AI improvement, i.e., an increase in $\beta$, raises $A$ and lowers $\tau$. 

\begin{remark}[Distinct managerial ability]\label{rem:corr}
Our model can be easily generalized to capture managerial ability distinct from that in the lower tier. Suppose that managerial ability $\theta^M$ differs from lower-tier ability $\theta$, and that $(\theta,\theta^M)$ are jointly normal with correlation $r\in(0,1]$, where $\theta^M$ has mean $\mu_M>0$ and standard deviation $\sigma_M$, and that $\varepsilon$ is independent of $\theta^M$ given $\theta$. Then $\E[\theta^M\mid y]\sim N(\mu_M,(r\sigma_M\tau/\sigma_\theta)^2)$, and the results of Sections~\ref{sec:add} and~\ref{sec:adoption} hold with $\mu$ replaced by $\mu_M$ in the upper tier and $\tau$ replaced by $r\sigma_M\tau/\sigma_\theta$. Imperfect correlation scales the precision of screening but does not change how AI affects it. Our results continue to hold qualitatively.
\end{remark}

\section{Optimal Promotion Standard and Its Implications}\label{sec:add}

This section characterizes whom the firm promotes and how AI changes the shape of the organization. The firm's dynamic problem has a closed-form solution.

Let $x_t$ denote the mass of young workers hired in period $t-1$, who form the pool of screened workers at the start of period $t$. In period $t$ the firm promotes a fraction $p_t$ of this pool and hires $x_{t+1}$ young workers. Its profit is $x_{t+1}A+\gamma x_tp_tQ(p_t,\tau)$. Taking the initial pool $x_0\in[0,1]$ as given, it chooses $\{p_t,x_{t+1}\}$ to maximize
\begin{equation}\label{eq:problem}
\sum_{t=0}^{\infty}\delta^t\bigl[x_{t+1}A+\gamma x_tp_tQ(p_t,\tau)\bigr]\quad\text{subject to}\quad x_{t+1}+p_tx_t\le1.
\end{equation}

\subsection{The optimal promotion standard}\label{sec:standard}

Let $\ell(z)\equiv\phi(z)-z[1-\Phi(z)]$ denote the standard normal loss function, so that $\E[(\that-\thb)^+]\equiv\E[\max\lbrace\that-\thb,0\rbrace]=\tau\ell((\thb-\mu)/\tau)$ for any threshold $\thb$.

\begin{proposition}[Promotion standard]\label{prop:standard}
The optimal policy is to fill all positions and, in every period and for every pool $x_t$, to promote a worker if and only if $\that\ge\thb$, where $\thb$ is the unique solution of
\begin{equation}\label{eq:fixedpoint}
\gamma\thb=A+\delta\Lambda,\qquad\text{where}\qquad\Lambda\equiv\gamma\,\E\bigl[(\that-\thb)^+\bigr]=\gamma\tau\,\ell\!\left(\frac{\thb-\mu}{\tau}\right).
\end{equation}
Thus the promotion rate is invariant across periods, $p^*=1-\Phi((\thb-\mu)/\tau)$.
The value of a firm that inherits a pool $x$ of screened workers from the previous period is
\begin{equation}\label{eq:value}
V(x)=\frac{\gamma\thb}{1-\delta}+\Lambda x.
\end{equation}
\end{proposition}

Note that a naive standard would promote every worker who is expected to produce more as a manager than a newly hired worker produces, that is, every worker with $\gamma\that\ge A$. The optimal standard is stricter. It takes into account the fact that a young worker produces $A$ on average today and, because she is screened, also carries an option value $\Lambda=\gamma\E[(\that-\thb)^+]$: she will be promoted and produce in the upper tier if she turns out to be better than the standard. Condition~\eqref{eq:fixedpoint} says that at the optimum the marginal manager, a worker who just meets the standard, produces exactly the total value of a position filled by a young worker, which is her average output $A$ plus her discounted option value. These two terms are the two channels through which AI affects the firm. AI raises the output of the average worker, which we call the \emph{production channel}, and it lowers the precision of screening, and with it the option value of a worker at any given standard, which we call the \emph{screening channel}.

The value of the firm in~\eqref{eq:value} follows the same logic. The first term is what the firm's positions are worth when they are filled with young workers: by~\eqref{eq:fixedpoint} each position is worth $\gamma\thb$ per period, forever. The second term is what the inherited pool adds. A screened worker gives the firm the option of filling a position with a manager who is better than the standard instead of a young worker, and this option is worth $\Lambda$. Hence $\Lambda x$ is the total value of the inherited pool. 

Since $x_{t+1}=1-p^*x_t$, the firm converges to a steady state with $1/(1+p^*)$ workers and $p^*/(1+p^*)$ managers, so that the promotion rate $p^*$ is also the ratio of managers to workers. As $\delta\to1$ the optimal promotion rate maximizes steady-state profit per position, $[A+\gamma pQ(p,\tau)]/(1+p)$.

\subsection{Comparative statics with respect to AI}\label{sec:cs}

An AI improvement, that is, an increase in $\beta$, raises the output of the average worker $A$ and lowers the precision of screening $\tau$. We ask how the production channel and the screening channel together change the promotion standard, and hence the structure of the organization, the quality of its managers and its value.

\begin{proposition}[Organization structure]\label{prop:shape} 
\begin{enumerate}
\item[(i)] Production channel: $p^*$ is strictly decreasing in $A$.
\item[(ii)] Screening channel: $p^*$ is strictly increasing in $\tau$ if $A>\gamma\mu$, strictly decreasing in $\tau$ if $A<\gamma\mu$, and independent of $\tau$ if $A=\gamma\mu$. 
\item[(iii)] AI improvement: $p^*$ is strictly decreasing in $\beta$ if and only if
\begin{equation}\label{eq:ratio}
(1-\beta)^3\frac{\sigma_\theta^2}{\sigma_\varepsilon^2}>\frac{\gamma\mu-a}{a-\mu} .
\end{equation}
If $\gamma\mu\le a$, an AI improvement therefore lowers the ratio of managers to workers at every share of AI. This is the case, in particular, whenever an average worker produces more in the lower tier than in the upper tier, $\gamma\mu<A$. If $\gamma\mu>a$, it lowers the ratio only when the share of AI is below a threshold, and raises it above the threshold.
\end{enumerate}
\end{proposition}

Part (i) says that when workers become more productive, a position in the lower tier is worth more, the standard rises and fewer workers are promoted. Part (ii) says that the sign of the screening channel depends on whether an untested worker produces more in the lower tier ($A>\gamma\mu$) or in the upper tier ($A<\gamma\mu$). In the first case, upper-tier positions are worth filling only with workers who have been found to be better than average. As screening weakens, fewer workers can be identified as such, and the upper tier shrinks. As $\tau\to0$ the upper tier disappears. In the second case an untested worker produces more as a manager, so that a firm that learned nothing about its workers would promote all of them. Screening lets it withhold promotion from workers whose expected ability falls short of the standard. As screening weakens, fewer workers can be told apart from the average, more are promoted, and the upper tier expands.

\begin{figure}[!htb]
\centering
\begin{tikzpicture}
\begin{groupplot}[
  group style={group size=4 by 1, horizontal sep=0.95cm},
  width=0.285\textwidth, height=5.2cm,
  xlabel={share of AI $\beta$}, xmin=0, xmax=0.9, xtick={0,0.3,0.6,0.9},
  tick label style={font=\scriptsize}, label style={font=\footnotesize}, title style={font=\footnotesize},
  legend style={font=\scriptsize, draw=none, fill=none, legend cell align=left},
]
\nextgroupplot[title={value of the firm~$V(0)$}, ymin=0.7, ymax=1.3, legend pos=south west]
\addplot[thick] table[x=beta,y=vL]{\datshare};
\addlegendentry{process-driven}
\addplot[thick, dashed] table[x=beta,y=vH]{\datshare};
\addlegendentry{talent-driven}
\nextgroupplot[title={long-run profit}, ymin=0.7, ymax=1.3]
\addplot[thick] table[x=beta,y=piL]{\datshare};
\addplot[thick, dashed] table[x=beta,y=piH]{\datshare};
\nextgroupplot[title={managers per worker~$p^*$}, ymin=0.2, ymax=0.55]
\addplot[thick] table[x=beta,y=pL]{\datshare};
\addplot[thick, dashed] table[x=beta,y=pH]{\datshare};
\nextgroupplot[title={manager quality~$Q^*$}, ymin=2, ymax=4.2]
\addplot[thick] table[x=beta,y=QL]{\datshare};
\addplot[only marks, mark=*, mark size=1.6pt] table[x=beta,y=Q]{\datsharepeak};
\addplot[thick, dashed] table[x=beta,y=QH]{\datshare};
\end{groupplot}
\end{tikzpicture}
\caption{The value of the firm, long-run profit, the ratio of managers to workers and manager quality as functions of the share of AI. The first panel plots the value of the firm that starts with no workers, $V(0)=\gamma\bar\theta/(1-\delta)$. The second plots the long-run per-period profit in the steady state; it equals $(1-\delta)V(1/(1+p^*))$. Both are relative to their level at $\beta=0$. The third and forth panel plots the number of managers per worker and average manager quality, respectively. Parameters: $\mu=1$, $a=2$, $\sigma_\theta=3$, $\sigma_\varepsilon=0.5$, $\delta=0.9$, for a process-driven firm ($\gamma=1.1$, solid) and a talent-driven firm ($\gamma=8$, dashed). The dot marks the share of AI at which manager quality peaks in the process-driven firm.}
\label{fig:share}
\end{figure}
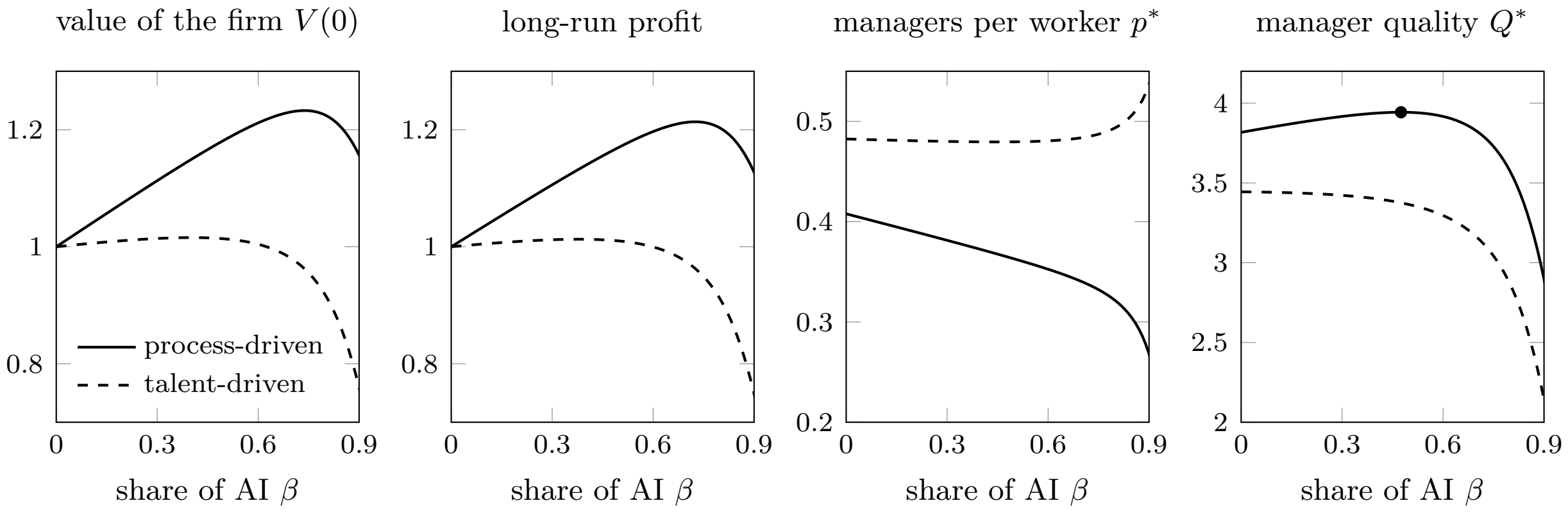

Part (iii) combines the two channels. The left-hand side of~\eqref{eq:ratio} measures how much output still reveals about ability. It is high when the share of AI is low and when ability varies a lot relative to noise. The right-hand side compares two gaps: the amount by which an average manager outproduces the technology on its own, $\gamma\mu-a$, and the amount by which the technology outproduces the average worker, $a-\mu$. In a process-driven organization the right-hand side is not positive ($\gamma\mu\le a$), the condition always holds, and AI makes the organization more bottom-heavy at every share of AI. In a talent-driven organization the right-hand side is positive ($\gamma\mu>a$). It is then lower, so that an AI improvement is more likely to lower the promotion rate, when the technology is better (a higher $a$), when the average worker is less able (a lower $\mu$), and when results at the top depend less on ability (a lower $\gamma$). In such an organization the screening channel also takes over once the share of AI is high enough: because little can be learned about workers, the firm fills the upper tier less selectively, and $p^*$ is strictly increasing in $\beta$. The third panel of Figure~\ref{fig:share} shows both outcomes.

These contrasting outcomes offer a way to reconcile two bodies of evidence on the ratio of managers to workers, which point in opposite directions. The first finds flatter organizations. \citet{babina2023firm}, who study investments in AI made before generative AI, find that they are associated with a larger share of junior employees and smaller shares of middle managers and senior employees. \citet{ewens2025corporate} find that public firms reduce the number of their hierarchical layers after adopting AI, and \citet{harter2026span} reports wider spans of control. The second, on generative AI, finds the opposite change in composition: junior employment falls relative to senior employment in adopting firms and in exposed occupations \citep{hosseini2025seniority,brynjolfsson2025canaries}. The model suggests that the two need not conflict. The ratio of managers to workers should fall where the organization is process-driven or the share of AI is still low. In contrast, it should rise where the organization is talent-driven and AI is used heavily.

Next, we present comparative statics on manager quality. Let $Q^*\equiv Q(p^*,\tau)$ denote the average ability of managers under the optimal promotion standard.

\begin{proposition}[Manager quality]\label{prop:quality}
\begin{enumerate}
\item[(i)] Production channel: $Q^*$ is strictly increasing in $A$.
\item[(ii)] Screening channel: $Q^*$ is strictly increasing in $\tau$.
\item[(iii)] AI improvement: $Q^*$ is strictly decreasing in $\beta$ if and only if
\begin{equation}\label{eq:qualitybeta}
a-\mu\;<\;\gamma\Bigl(-\frac{\mathrm{d}\tau}{\mathrm{d}\beta}\Bigr)\Bigl[\delta\,\phi\!\left(\frac{\thb-\mu}{\tau}\right)+(1+\delta p^*)\Bigl(\frac{\tau}{Q^*-\thb}-\frac{\thb-\mu}{\tau}\Bigr)\Bigr],
\end{equation}
where $-\mathrm{d}\tau/\mathrm{d}\beta>0$ is the rate at which a higher share of AI lowers the precision of screening, and the term in square brackets is positive. The right-hand side is strictly increasing in $\gamma$ and strictly decreasing in $A$.
\end{enumerate}
\end{proposition}

Part (i) says that when workers become more productive the standard rises, so that the firm selects its managers more strictly. Part (ii) says that weaker screening lowers the quality of managers. When $A<\gamma\mu$ this is immediate, since by Proposition~\ref{prop:shape}(ii) weaker screening makes the firm both less informed and less selective. When $A>\gamma\mu$ the firm becomes more selective, which by itself raises quality, and the proposition shows that this response never offsets the loss of information.

Part (iii) weighs the two channels. The left-hand side of~\eqref{eq:qualitybeta} is the gain in the output of the average worker, which raises the standard via the production channel, as in part (i). The right-hand side is the screening channel, and the two terms in the square brackets are its two parts. The first term, $\delta\phi((\thb-\mu)/\tau)$, is the effect of weaker screening on the standard: a screened worker is worth less, so that the firm lowers its standard. It reflects the loss in option value, since $\partial\Lambda/\partial\tau=\gamma\phi((\thb-\mu)/\tau)$ at a given standard. The second term, in which $\tau/(Q^*-\thb)-(\thb-\mu)/\tau>0$ is multiplied by $1+\delta p^*$, is the effect on selection: at any given standard, the workers who are promoted are less able on average, because their expected ability exceeds the standard by less. An AI improvement therefore raises the quality of managers only when the gain in worker output is large enough to make the firm sufficiently more selective. The last statement of part (iii) says where this is more likely. The effect of weaker screening is larger when $\gamma$ is high relative to $A$, so that AI is more likely to lower the quality of managers in talent-driven organizations. The fourth panel of Figure~\ref{fig:share} shows both outcomes. In the process-driven firm (solid line; low $\gamma$) the quality of managers first rises, up to the share of AI marked by the dot, and then falls. In the talent-driven firm (dashed line; high $\gamma$) it falls from the start. AI is therefore most likely to lower the quality of managers precisely where that quality matters most.

\begin{proposition}[Value of the firm]\label{prop:value}
\begin{enumerate}
\item[(i)] Value of the firm: an AI improvement raises the value $V(x)$ of a firm with any pool $x$ of screened workers who produced before the improvement if and only if
\begin{equation}\label{eq:marginal}
a-\mu\;>\;\delta\gamma\,\phi\!\left(\frac{\thb-\mu}{\tau}\right)\Bigl(-\frac{\mathrm{d}\tau}{\mathrm{d}\beta}\Bigr),\qquad\text{where}\qquad-\frac{\mathrm{d}\tau}{\mathrm{d}\beta}=\frac{\sigma_\theta^2\sigma_\varepsilon^2}{[(1-\beta)^2\sigma_\theta^2+\sigma_\varepsilon^2]^{3/2}} .
\end{equation}
\item[(ii)] Long-run profit: in the steady state, profit per period is $\gamma\thb+(1-\delta)\Lambda/(1+p^*)$. An AI improvement raises it if and only if
\begin{equation}\label{eq:longrun}
a-\mu\;>\;\bigl[\delta+(1-\delta)\omega\bigr]\,\gamma\,\phi\!\left(\frac{\thb-\mu}{\tau}\right)\Bigl(-\frac{\mathrm{d}\tau}{\mathrm{d}\beta}\Bigr),
\end{equation}
where $\omega>0$ depends only on $p^*$ and $\delta$ and is given in the proof. Hence an AI improvement that raises long-run profit also raises the value of the firm, but the converse does not hold.
\item[(iii)] Comparison across firms: if the firm promotes at most half of its workers, that is, if $p^*\le1/2$, the right-hand sides of~\eqref{eq:marginal} and~\eqref{eq:longrun} are both strictly increasing in $\gamma$ and strictly decreasing in $A$.
\end{enumerate}
\end{proposition}

The left-hand side of~\eqref{eq:marginal} is the gain in the output of the average worker from a higher share of AI. The right-hand side is the discounted loss in the option value of a screened worker: at a given standard, $\partial\Lambda/\partial\tau=\gamma\phi((\thb-\mu)/\tau)$, so that the right-hand side equals $\delta\,(\partial\Lambda/\partial\tau)(-\mathrm{d}\tau/\mathrm{d}\beta)$. AI does not necessarily raise the value of the firm, even though it raises the output of the average worker. For a given standard, the loss is larger when the organization is talent-driven (high $\gamma$) and when the firm is patient (high $\delta$). It is also larger when the standard $\thb$ is close to the ability of the average worker $\mu$, where the density $\phi$ is highest, so that many promotion decisions are marginal and information is valuable.

The standard is itself chosen by the firm, and part (iii) takes this endogeneity into account. Note that the density in~\eqref{eq:marginal} depends on the fraction of workers that the firm promotes: it is highest when half of them are promoted, and it is low when promotion is rare. A higher $\gamma$ raises the loss, that is, the right-hand side of~\eqref{eq:marginal}, for two reasons. First, ability matters more at the top, so that the same loss of information is more costly. Second, a higher $\gamma$ lowers the standard $\thb$: when ability is worth more at the top, workers of somewhat lower expected ability become worth promoting, and the firm promotes a larger fraction of each cohort. Thus, if the firm promotes fewer than half of its workers, a higher $\gamma$ moves $\thb$ toward $\mu$ from above. More workers are then close to the standard, the density $\phi((\thb-\mu)/\tau)$ is higher, and weaker screening is more costly. A higher $A$ works in the opposite direction. The condition is thus easier to satisfy when $\gamma$ is low relative to $A$: AI is more likely to pay off in process-driven organizations, and in organizations whose workers are productive in the lower tier relative to what they would add at the top. When the firm promotes more than half of its workers, a higher $\gamma$ moves the standard further below the average worker. The second effect is then reversed, and the total effect is ambiguous. 

The condition also speaks to how much AI the firm wants. The gain from a higher share of AI is the same at every level, $a-\mu$ per unit. The loss per unit, on the right-hand side of~\eqref{eq:marginal}, is the product of two terms. The first, $-\mathrm{d}\tau/\mathrm{d}\beta$, is the rate at which screening deteriorates, and it grows with $\beta$. The second is the density of workers at the standard, which changes as the firm adjusts its standard and becomes small if promotion becomes rare. Unless the density falls faster than the first term grows, the cost of AI rises with its share, and the value of the firm can then be highest at an interior share of AI: the firm wants AI to do part of the job but not all of it.

Part (ii) concerns long-run profit, which compares steady states before and after an increase in the share of AI. Conditions~\eqref{eq:marginal} and~\eqref{eq:longrun} differ only in the weight on the loss of screening. In~\eqref{eq:marginal} the loss is discounted, because it arrives one period after the gain in output. In~\eqref{eq:longrun} the weight is larger: in the long run the gain and the loss occur in the same period, and $\omega$, which is close to one in our examples, accounts for the long-run effect of weaker screening. The bar is therefore higher for long-run profit than for the value of the firm, and the two conditions coincide as $\delta\to1$. By part (iii), the comparison across firms is the same for both.

Figure~\ref{fig:share} illustrates Propositions~\ref{prop:shape}, \ref{prop:quality} and~\ref{prop:value} for a process-driven and a talent-driven firm. In the process-driven firm $\gamma\mu<a$, and the ratio of managers to workers falls at every share of AI. In the talent-driven firm $\gamma\mu>a$, and the ratio falls until AI accounts for 45 percent of output and rises thereafter. Manager quality illustrates part (iii) of Proposition~\ref{prop:quality}. In the process-driven firm it rises from $3.82$ to $3.94$ until AI accounts for 48 percent of output, because the production channel dominates, and it falls thereafter, to $2.90$ at a share of AI of 90 percent. In the talent-driven firm the screening channel dominates at every share of AI, and quality falls from the start, from $3.44$ to $2.14$ at a share of 90 percent. The value of the firm is highest at an interior share of AI: 74 percent of output in the process-driven firm and 40 percent in the talent-driven firm. Long-run profit is highest at a slightly lower share of AI, 73 and 38 percent. Table~\ref{tab:summary} summarizes the direction of these effects.

\begin{table}[tbp]
\centering
\caption{The direction of the effects of AI. The first two columns give the effect of each channel (Propositions~\ref{prop:shape} to~\ref{prop:value}). The last two give the effect of a higher share of AI in the two firms of Figure~\ref{fig:share}, where ``$\uparrow$ then $\downarrow$'' means that the outcome rises at low shares and falls at high shares.}
\label{tab:summary}
\small\setlength{\tabcolsep}{4pt}
\begin{tabular}{lcccc}
\toprule
 & Production channel & Screening channel & \multicolumn{2}{c}{Higher share of AI} \\
 & (higher worker output) & (weaker screening) & Process-driven & Talent-driven \\
\cmidrule(lr){2-2}\cmidrule(lr){3-3}\cmidrule(lr){4-5}
Managers per worker & $\downarrow$ & $\downarrow$ if $A>\gamma\mu$, $\uparrow$ if $A<\gamma\mu$ & $\downarrow$ & $\downarrow$ then $\uparrow$ \\
Quality of managers & $\uparrow$ & $\downarrow$ & $\uparrow$ then $\downarrow$ & $\downarrow$ \\
Value of the firm & $\uparrow$ & $\downarrow$ & $\uparrow$ then $\downarrow$ & $\uparrow$ then $\downarrow$ \\
Long-run profit & $\uparrow$ & $\downarrow$ & $\uparrow$ then $\downarrow$ & $\uparrow$ then $\downarrow$ \\
\bottomrule
\end{tabular}
\end{table}

\paragraph{Talent-driven and process-driven organizations.} The parameter $\gamma$ captures a familiar distinction. In talent-driven organizations the judgment of one person at the top is applied across many decisions or to large stakes, so that results depend heavily on who holds the position: partners in law and consulting firms, portfolio managers, principal investigators, creative directors, senior surgeons. In process-driven organizations the upper tier supervises a standardized process, and results depend mostly on the system: shift supervisors in restaurant and retail chains, team leaders in call centers and warehouses, supervisors of back-office processing. Empirically, there is ample evidence that the ability of managers matters for output, with magnitudes that differ across settings. In a large service company, \citet{lazear2015value} estimate that replacing a boss in the bottom tenth of the distribution by one in the top tenth raises the output of a team by about as much as adding a worker to a team of nine, and that the average boss contributes about 1.75 times as much as the average worker. \citet{metcalfe2023managers} find that replacing a store manager at the bottom of the distribution by one at the top could raise the productivity of a store by 50 to 100 percent, and \citet{fenizia2022managers} that a one-standard-deviation increase in managerial talent raises the productivity of a public office by about 10 percent.

\paragraph{Complementary tiers.} In many organizations the two tiers complement each other: managers direct, coordinate and leverage the work of the lower tier. Online Appendix~\ref{sec:mult} studies this case with the multiplicative technology $Y=LM$. The production channel then no longer affects the structure of the organization, because the productivity of workers multiplies the output of the whole organization. Weaker screening always raises the ratio of managers to workers and lowers manager quality (Proposition~\ref{prop:mult}): the firm replaces manager quality with manager quantity. Both channels are still present, and each typically has a larger effect on profit than in the main model.

\section{Transition}\label{sec:adoption}

The comparative statics of Section~\ref{sec:add} compare firms that have always operated with a given share of AI. We now ask what happens when a firm moves from a lower to a higher share of AI, and we show that what is observed in the first period after the change can be misleading about its long-run effect.

Suppose that the firm is in the steady state with a share $\beta_0$ of AI and that, unexpectedly, from period $0$ onward its young workers produce with a higher share $\beta_1>\beta_0$. We call period $0$ the adoption period. The firm's promotion standard adjusts at once, in period~$0$, because it reflects the value of a position from then on. The quality of screening adjusts with a lag of one generation, because the managers of the adoption period are drawn from a pool that was screened in period~$-1$, with the lower share of AI. In the adoption period the firm thus combines the higher output of its young workers with managers selected under the old, more informative, regime. The loss of screening arrives only one period later.

Proposition~\ref{prop:transition} in Online Appendix~\ref{sec:transitionapp} states the results formally, and here we describe them briefly. The transition has two consequences. First, profit always rises in the adoption period, whatever the long-run effect of AI. An evaluation of AI based on that period therefore shows a gain even when AI lowers long-run profit, which by Proposition~\ref{prop:value} is the case when the gain in worker output is small relative to the loss of screening. Second, the shape of the organization can move at first in the opposite direction to its long-run change. If the gain in the output of the average worker is smaller than the discounted loss in the option value of a screened worker, a position filled by a young worker is worth less than before. The firm lowers its standard, promotes more of the pool that it inherits, and hires fewer young workers, so that it becomes more top-heavy. From the next period on its pools are screened with the heavier use of AI, and in a process-driven organization the ratio of managers to workers then falls below its initial level (Proposition~\ref{prop:shape}). The evidence that generative AI lowers junior employment relative to senior employment \citep{hosseini2025seniority,brynjolfsson2025canaries} comes from the first years of adoption. Such a snapshot need not indicate the shape that the organization will eventually take. We encourage future empirical work along these lines.

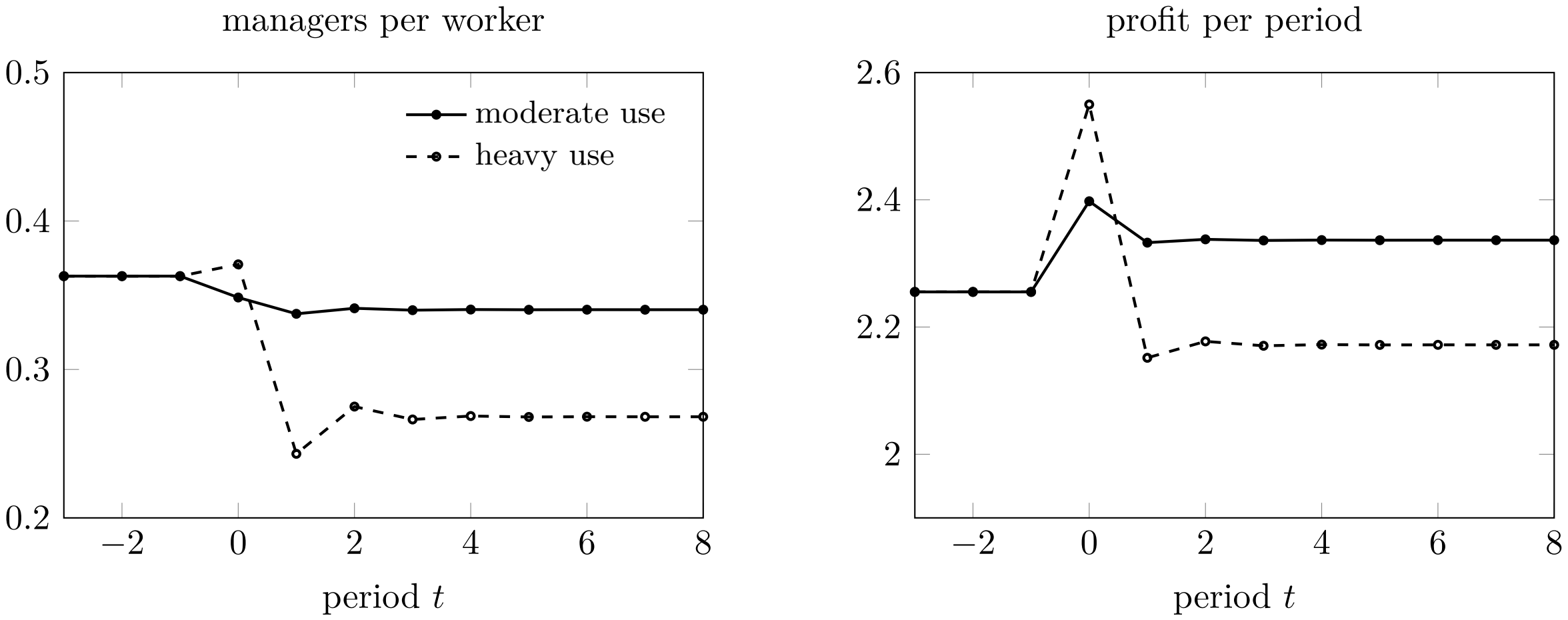
\begin{figure}[!htb]
\centering
\begin{tikzpicture}
\begin{groupplot}[
  group style={group size=2 by 1, horizontal sep=2.1cm},
  width=0.48\textwidth, height=6cm,
  xlabel={period $t$}, xmin=-3, xmax=8, xtick={-2,0,2,4,6,8},
  tick label style={font=\small}, label style={font=\small}, title style={font=\small},
  legend style={font=\footnotesize, draw=none, fill=none, legend cell align=left},
]
\nextgroupplot[title={managers per worker}, ymin=0.2, ymax=0.5, legend pos=north east]
\addplot[thick, mark=*, mark size=1pt] table[x=t,y=rG]{\dattransition};
\addlegendentry{moderate use}
\addplot[thick, dashed, mark=o, mark size=1pt, mark options={solid}] table[x=t,y=rL]{\dattransition};
\addlegendentry{heavy use}
\nextgroupplot[title={profit per period}, ymin=1.9, ymax=2.6]
\addplot[thick, mark=*, mark size=1pt] table[x=t,y=piG]{\dattransition};
\addplot[thick, dashed, mark=o, mark size=1pt, mark options={solid}] table[x=t,y=piL]{\dattransition};
\end{groupplot}
\end{tikzpicture}
\caption{Transition after the share of AI rises in period $0$. Parameters as in Figure~\ref{fig:share} with $\gamma=1.1$. Before: $\beta=0.5$, so $A=1.50$ and $\tau=2.85$. After: $\beta=0.7$ ($A=1.70$, $\tau=2.62$, moderate use) or $\beta=0.9$ ($A=1.90$, $\tau=1.54$, heavy use).}
\label{fig:transition}
\end{figure}

Figure~\ref{fig:transition} shows two examples for the process-driven firm of Figure~\ref{fig:share}, in which the share of AI rises from $0.5$ to $0.7$ (moderate use) or to $0.9$ (heavy use). The output of the average worker in the lower tier rises by 13 percent with moderate use of AI and by 27 percent with heavy use of AI. With moderate use, the higher share of AI raises the promotion standard by 4 percent. The ratio of managers to workers falls at once and settles at $0.34$, down from $0.36$. Profit rises by 6.3 percent in the adoption period and settles at a long-run gain of 3.6 percent. With heavy use, the higher share of AI lowers the standard by 2 percent, and lowers the value of the firm. The firm promotes more of the pool that it inherits, and the ratio of managers to workers first rises, from $0.36$ to $0.37$, before it falls to $0.27$. Profit rises by 13 percent in the adoption period, before falling to 4 percent below its initial level. An evaluation of AI based on the adoption period would overstate the long-run gain in the first example, and in the second it would have the wrong sign for profit and for the shape of the organization.

\section{Human capital}\label{sec:hc}

So far ability has been exogenous. We now assume that workers can invest in human capital. We show that AI weakens the incentive to do so, which is one more downside of AI for the firm. Online Appendix~\ref{sec:hcapp} contains the formal statements and proofs.

A young worker can raise her ability by a costly investment that the firm does not observe. Her pay in the lower tier is fixed, and promotion carries a rent, so that the prospect of promotion is her only reason to invest. As in models of career concerns, each worker invests in order to shift the firm's belief about her, although in equilibrium the firm is not fooled. The firm cannot commit to its promotion decisions: in each period it promotes workers according to the standard that is optimal at that point, taking their ability as given.

A worker invests more when promotion responds more to her ability, and two things determine this. The first is the precision of screening: promotion responds less to ability when output says less about it. The second is how contested promotion is. Investment is highest when half of each cohort is promoted, and low when promotion is either rare or close to automatic. AI lowers the precision of screening, and it changes the promotion rate. Proposition~\ref{prop:hceq} shows that the second effect never outweighs the first in a firm that promotes at most half of its workers, so that an AI improvement lowers investment in any such firm. Investment can rise only in a firm that promotes most of its workers, and only if the gain in worker output is large: AI then makes the firm so much more selective that promotion, which was close to automatic, becomes contested.

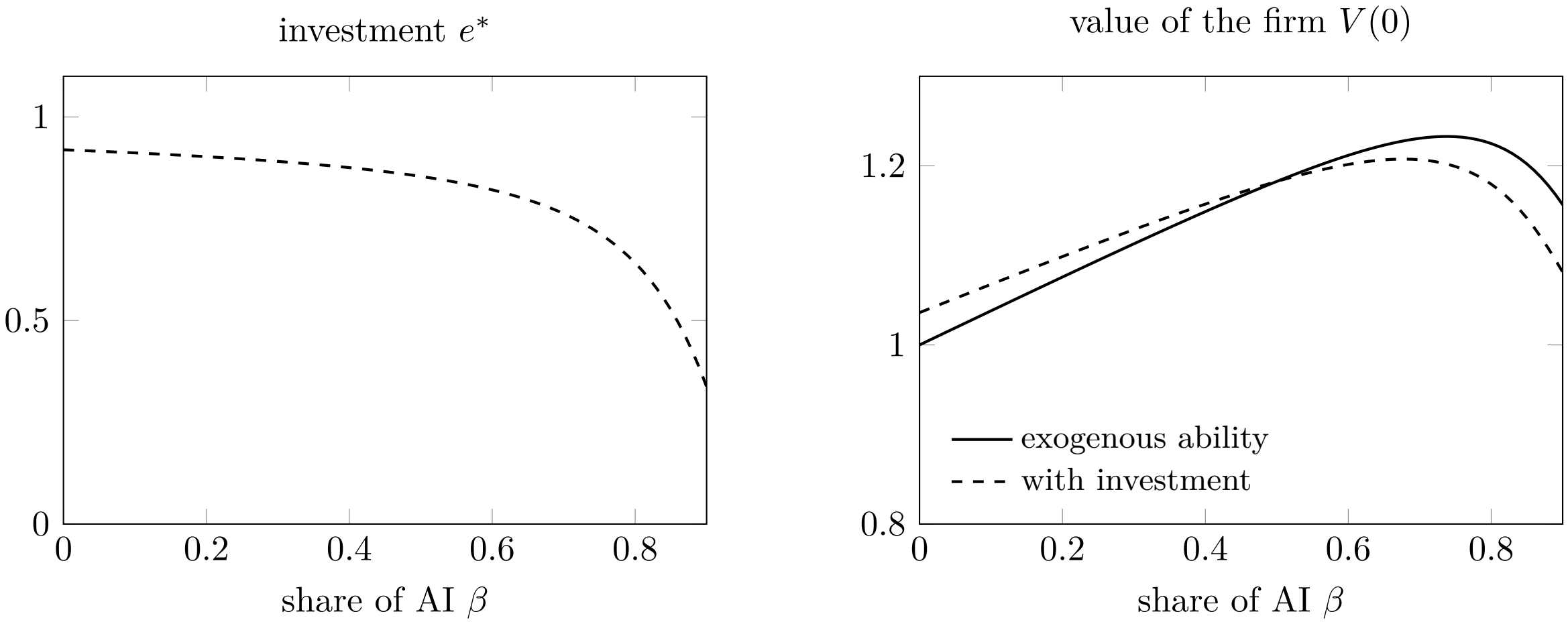
\begin{figure}[!htb]
\centering
\begin{tikzpicture}
\begin{groupplot}[
  group style={group size=2 by 1, horizontal sep=2.1cm},
  width=0.48\textwidth, height=6cm,
  xlabel={share of AI $\beta$}, xmin=0, xmax=0.9,
  tick label style={font=\small}, label style={font=\small}, title style={font=\small},
  legend style={font=\footnotesize, draw=none, fill=none, legend cell align=left},
]
\nextgroupplot[title={investment~$e^*$}, ymin=0, ymax=1.1]
\addplot[thick, dashed] table[x=beta,y=eH]{\datsharehc};
\nextgroupplot[title={value of the firm~$V(0)$}, ymin=0.8, ymax=1.3, legend pos=south west]
\addplot[thick] table[x=beta,y=v]{\datsharehc};
\addlegendentry{exogenous ability}
\addplot[thick, dashed] table[x=beta,y=vH]{\datsharehc};
\addlegendentry{with investment}
\end{groupplot}
\end{tikzpicture}
\caption{Investment and the value of the firm as functions of the share of AI. In the right-hand panel ability is exogenous (solid) or chosen by workers (dashed), and the value of the firm is relative to its level at $\beta=0$ with exogenous ability. Parameters as in Figure~\ref{fig:share} with $\gamma=1.1$. The parameters of the investment problem are given in Online Appendix~\ref{sec:hcapp} and are chosen so that average ability at $\beta=0.5$ is the same as when ability is exogenous.}
\label{fig:sharehc}
\end{figure}

Lower investment adds to the cost of AI. A cohort that works with more AI is less able as well as less precisely screened, and the ability that it fails to acquire would have added to the output of the lower tier and, for the workers who are promoted, to the output of the upper tier one period later. The condition under which AI raises the value of the firm is therefore stricter than in Proposition~\ref{prop:value}: an AI improvement that would raise the value of the firm if ability were exogenous may lower it. Figure~\ref{fig:sharehc} shows how much this matters for the process-driven firm of Figure~\ref{fig:share}, with the parameters of the investment problem chosen so that the firm is in the same position at the share $\beta=0.5$ as when ability is exogenous. The firm promotes fewer than half of its workers at every share of AI, and investment falls throughout, slowly at first and then quickly: from $0.92$ without AI to $0.85$ at a share of AI of 50 percent and $0.34$ at a share of 90 percent. With investment, the value of the firm rises by less, or falls by more, when the share of AI increases, and the share that maximizes it falls from 74 to 68 percent of output.%

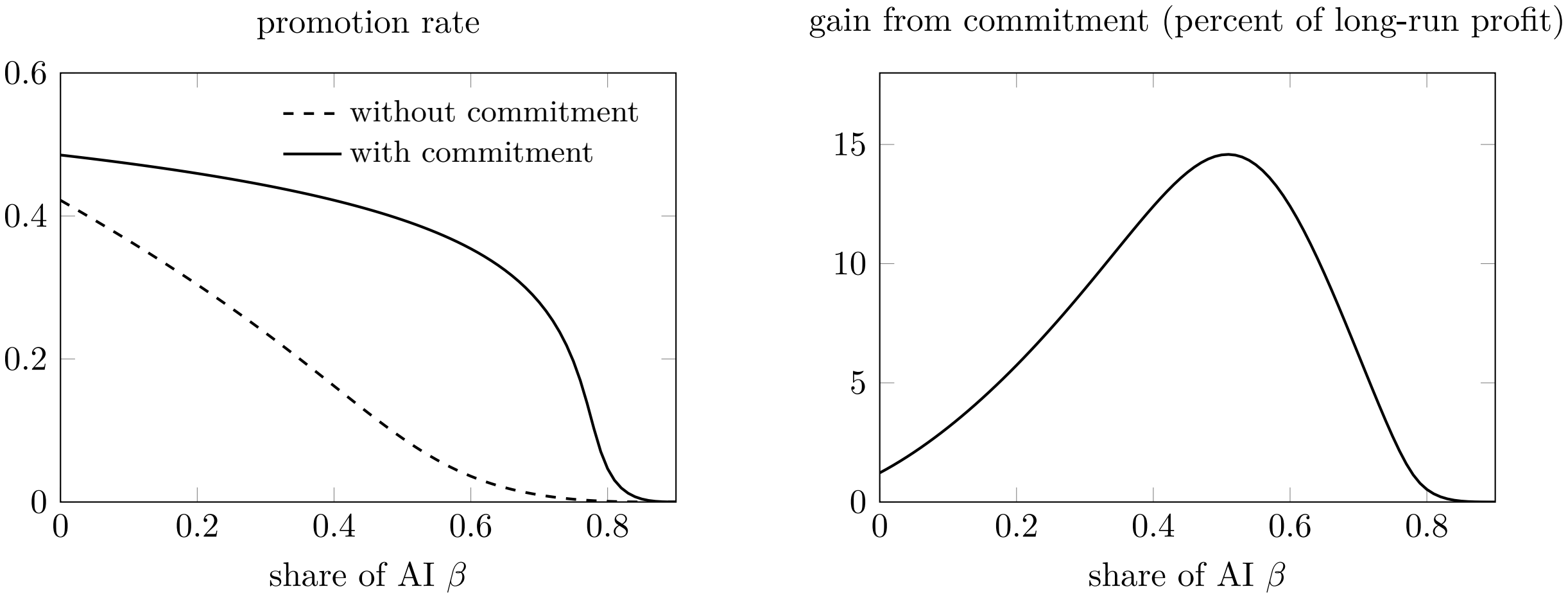
\begin{figure}[!htb]
\centering
\begin{tikzpicture}
\begin{groupplot}[
  group style={group size=2 by 1, horizontal sep=2.1cm},
  width=0.48\textwidth, height=6cm,
  xlabel={share of AI $\beta$}, xmin=0, xmax=0.9,
  tick label style={font=\small}, label style={font=\small}, title style={font=\small},
  legend style={font=\footnotesize, draw=none, fill=none, legend cell align=left},
]
\nextgroupplot[title={promotion rate}, ymin=0, ymax=0.6, legend pos=north east]
\addplot[thick, dashed] table[x=beta,y=pn]{\datcommitbeta};
\addlegendentry{without commitment}
\addplot[thick] table[x=beta,y=pc]{\datcommitbeta};
\addlegendentry{with commitment}
\nextgroupplot[title={gain from commitment (percent of long-run profit)}, ymin=0, ymax=18]
\addplot[thick] table[x=beta,y expr=100*\thisrow{gain}]{\datcommitbeta};
\end{groupplot}
\end{tikzpicture}
\caption{AI and the value of commitment, for a patient firm ($\delta\to1$) that promotes few of its workers and whose workers respond strongly to incentives. Left: the promotion rate without commitment and the rate that the firm would choose if it could commit. Right: the gain in long-run profit from commitment. The parameters are given in Online Appendix~\ref{sec:hcapp}.}
\label{fig:commit}
\end{figure}

Finally, promotion is subject to a familiar hold-up problem. Investment is sunk when the firm decides whom to promote, so that a firm that promotes fewer than half of its workers promotes fewer of them than it would have liked to promise (Proposition~\ref{prop:commit}). Our interest is in how AI changes the value of such a promise, and two forces work in opposite directions. AI lowers the precision of screening, which weakens the incentive role of promotion and with it the gain from commitment. But where AI makes the firm more selective, promotion becomes scarcer, and each additional promotion then does more for incentives. Either force can dominate. In the example of Figure~\ref{fig:sharehc}, where the firm promotes about a third of its workers when the share of AI is 50 percent, the gain from commitment falls with the share of AI, from $0.8$ to $0.4$ percent of long-run profit. The opposite case is illustrated by Figure~\ref{fig:commit}, for a firm that promotes few of its workers and whose workers respond strongly to incentives. There commitment raises long-run profit by 1 percent without AI and by 15 percent at a share of AI of 50 percent, where the firm would promote 39 percent of each cohort if it could commit and promotes 9 percent when it cannot.

\FloatBarrier
\section{Discussion}\label{sec:discussion}

\paragraph{AI as a floor.} We have modeled AI as a uniform flattening of the relation between ability and output. An alternative is to model it as a floor: AI lifts the output of workers whose ability is below $a$ and leaves the others unaffected, so that a worker produces $\theta+\beta\max\{a-\theta,0\}+\varepsilon$. Workers below the floor then become harder to tell apart, while those above it are as visible as before. Proposition~\ref{prop:standard} still characterizes the promotion standard, and AI still raises output at the cost of weaker screening. In numerical examples, the firm's response depends on whether the workers whom AI makes alike (those whose ability is below $a$) are still worth promoting. If they are, a talent-driven organization becomes more top-heavy and its managers less able, as in our analysis. If they are not, the firm promotes only workers above the floor, and so has fewer managers, of higher quality. The short-run and long-run effects of AI on profit can still have opposite signs, as in Section~\ref{sec:adoption}.

\paragraph{AI that replaces workers.} In our model AI changes what junior workers produce but does not replace them. Suppose instead that AI can also run a junior position on its own. The argument behind Proposition~\ref{prop:standard} then shows that the firm keeps hiring junior workers if and only if AI on its own produces less than what a junior position is worth: a worker's output plus the value of the option to promote her. A firm that compares AI with the worker's output alone replaces its junior workers too early, and it gives up its only source of managers. The two uses of AI also interact. By making performance less informative, AI in the hands of workers lowers the value of that option and so makes replacing them more attractive. Replacement is least attractive in talent-driven organizations, where the option is worth most.

\paragraph{AI in the upper tier.} Suppose that AI also assists managers, raising the level of their output and lowering its sensitivity to ability, that is, lowering $\gamma$. The analysis of Section~\ref{sec:add} goes through, and a manager at the standard still produces the value of a position. Two things change. The higher level of output makes every manager more valuable and raises the promotion rate. The lower $\gamma$ makes ability matter less at the top, and since the option value of a screened worker is proportional to $\gamma$, screening is worth less to begin with. Other things equal, the loss of screening caused by AI in the lower tier is then less costly, which suggests that the two uses of AI reinforce each other.

\section{Managerial implications}\label{sec:managerial}

This section draws out six managerial implications and illustrates them with recent cases.

\paragraph{1. Count the screening value of junior positions.} Proposition~\ref{prop:standard} says that a junior position is worth the worker's current output \emph{plus} the option value of having observed her. A decision about junior headcount that looks only at output per position leaves out the second term. Firms disagree sharply on this margin. An internal presentation reported in 2025 showed that PwC planned to reduce entry-level hiring in the United States by about one third by its 2028 fiscal year, and the firm attributed lower campus hiring to technological change and low attrition \citep{shibu2025pwc}. In the same month the chief executive of Amazon Web Services called replacing junior staff with AI ``the dumbest thing I've ever heard,'' on the grounds that juniors are the least expensive employees, are the most engaged with AI tools, and are the people a firm will need to be experienced in ten years \citep{sharwood2025aws}. In 2026 IBM said that it would triple entry-level hiring in the United States, and its head of human resources asked what would happen in three to five years to a firm that stopped investing in entry-level hires \citep{fore2026ibm,mcconnon2026ibm}.

The public arguments for keeping junior positions are about training. Our analysis adds a second argument that holds even if juniors learned nothing: the lower tier is where the firm finds out who is good. It also qualifies that argument. AI lowers the option value of a junior position unless the firm acts to preserve the information that the position generates. Whether the pipeline argument justifies junior hiring therefore depends on the next two implications.

\paragraph{2. Protect the signal.} By Proposition~\ref{prop:value}, the cost of AI in the lower tier comes from the loss of information, and it is typically highest in talent-driven organizations, where results depend most on the ability of managers. The model suggests observing workers without AI is valuable. Google's chief executive said that the company would bring back at least one round of in-person interviews to make sure that candidates have the fundamentals, and McKinsey asks hiring managers to meet candidates in person before making an offer \citep{shibu2025interviews}. The same logic applies inside the firm, where the stakes are promotions: unassisted assignments, rotations through work in which AI helps little, and supervisors' direct observation are investments in the precision of screening $\tau$, and their cost in forgone output should be set against the option value in~\eqref{eq:fixedpoint}. A survey of about 9,700 workers by an AI vendor suggests why this matters: about half of the respondents said that AI had made them appear more experienced than they are, 39 percent had submitted AI-assisted work without saying so, and 19 percent said that such work had contributed to a promotion \citep{mealha2026workers}.

\paragraph{3. Or change what is measured.} The alternative to protecting the old signal is to build a new one. Remark~\ref{rem:corr} shows that what matters is the precision with which the lower tier reveals the ability that counts in the upper tier. The model takes that relation as given, but the remark suggests a conjecture: if AI takes over the part of junior work that said little about that ability, and the firm observes what remains, screening can improve. Several firms are moving in this direction. Meta told employees that some candidates for coding jobs would be allowed to use an AI assistant during interviews, a format it described as closer to the environment in which they will work \citep{koebler2025meta}. McKinsey has piloted graduate interviews in which candidates use the firm's internal AI tool and are assessed on how they prompt it and on the judgment with which they challenge and adapt its output \citep{irishtimes2026mckinsey}. Shopify told staff that the use of AI would factor into performance reviews \citep{cp2025shopify}. IBM reports that it has redesigned entry-level roles so that juniors spend less time on routine coding and more time with clients \citep{fore2026ibm}.

The chief executive of the law firm Cooley has gone further and predicted that, because AI will do much of the execution work, firms could identify future partners earlier than they do today \citep{hoffman2026cooley}. This is the opposite of the premise of this paper, but the two views can be reconciled. AI flattens differences in the tasks it assists. If junior work is left unchanged, performance becomes less informative and our results apply. If junior work is rebuilt around the judgment, client and strategy tasks that resemble the upper tier, and those tasks are observed, screening may become more precise than it was. The implication is that the precision of screening is a design variable. For each junior role, a manager should ask what a good outcome reveals about the person once AI is in use.

\paragraph{4. Do not judge adoption by its first results.} Section~\ref{sec:adoption} and Figure~\ref{fig:transition} show that the cost of weaker screening arrives one promotion cycle after adoption, while the productivity gain arrives at once. In the meantime the firm is run by managers who were selected under the old regime. Profit always rises in the adoption period, including when AI lowers it in the long run, so that an evaluation of AI based on the first years of use can overstate its value and can have the wrong sign. The practical counterpart is to track the performance of newly promoted managers by cohort, comparing those assessed mostly before and mostly after AI entered their work, and to treat that comparison as a leading indicator. The survey evidence cited above suggests that promotions already reflect AI-assisted performance to some degree.

\paragraph{5. Let the shape of the hierarchy follow from the kind of organization.} Gallup reports that the average number of people reporting to a manager in the United States rose from 10.9 in 2024 to 12.1 in 2025, links the increase to the removal of management layers, and cautions that wider spans are not by themselves a route to better performance \citep{harter2026span}. Our results say when wider spans are the right response to AI and when they are not. The answer depends first on how much results at the top depend on talent (Proposition~\ref{prop:shape}). In process-driven organizations, such as chains with standardized operations, AI calls for fewer managers per worker, and hence wider spans, whatever the AI's share of the job. In talent-driven organizations, such as partnerships, this holds only while AI does a modest part of the job. Once it is used heavily, the firm learns too little about its workers to be selective, and it promotes more of them. The answer also depends on how the two tiers work together. Where managers and workers are complements, AI calls for narrower spans however heavily it is used: each manager is of lower expected quality, and the firm needs more of them per worker (Proposition~\ref{prop:mult}). A firm that widens spans because AI makes workers more productive, without asking which case it is in, may be moving in the wrong direction.

\paragraph{6. Keep promotion credible as an incentive.} Section~\ref{sec:hc} shows that junior workers invest less in their skills when performance says less about them and when promotions are scarce, and both follow from AI when the hierarchy becomes more bottom-heavy. Because investment is sunk when promotions are decided, a firm that promotes a minority of its workers would like to commit in advance to a more generous promotion policy than it will choose after the fact. AI changes how much such a commitment is worth: less where it mainly makes performance less informative, and more where it makes promotion scarce (Figure~\ref{fig:commit}). Explicit promotion criteria and stable promotion rates are ways of making that commitment, and they matter more when delayering reduces the number of positions to be promoted into.

\section{Conclusion}\label{sec:conclusion}

AI makes the lower tier of an organization better at producing and worse at revealing talent. We have shown that this second effect lowers the quality of managers, that it changes the shape of the hierarchy in a direction that depends on how much results at the top depend on talent, that it can make a productive technology unprofitable, and that it arrives with a delay that makes it easy to miss. 

\appendix
\section{Proofs}\label{sec:proofs}
\setcounter{equation}{0}\renewcommand{\theequation}{A.\arabic{equation}}\def\theHequation{A.\arabic{equation}}

Throughout, $\phi$, $\Phi$ and $z_p$ are as defined in Section~\ref{sec:screening}, and $\ell(z)\equiv\phi(z)-z[1-\Phi(z)]$ is the standard normal loss function of Section~\ref{sec:standard}. Let $h(z)\equiv\phi(z)/[1-\Phi(z)]$ denote the hazard rate of the standard normal distribution. We use the following facts:
\begin{align}
&h'(z)=h(z)[h(z)-z]\quad\text{and}\quad h(z)>z\quad\text{for all }z,\label{eq:hfacts}\\
&\ell'(z)=-[1-\Phi(z)]\quad\text{and}\quad\ell(z)>0\quad\text{for all }z,\label{eq:lfacts}\\
&z[h(z)-z]<1\quad\text{for all }z>0,\label{eq:gordon}
\end{align}
where~\eqref{eq:gordon} follows from the bound $h(z)<z+1/z$ for $z>0$ \citep{gordon1941values}. We write
\begin{equation}\label{eq:g}
g(p,\tau)\equiv pQ(p,\tau)=p\mu+\tau\phi(z_p)
\end{equation}
for the total ability of those promoted, per member of the pool, where $Q$ is given by~\eqref{eq:Q}, and $g_p$ and $g_{pp}$ for its derivatives with respect to $p$. For the standard $\thb$ of Proposition~\ref{prop:standard}, we write $z^*$ for the distance of the standard from the ability of the average worker, in units of the precision of screening $\tau$. By Proposition~\ref{prop:standard} and~\eqref{eq:Q},
\begin{equation}\label{eq:zstar}
z^*\equiv\frac{\thb-\mu}{\tau},\qquad p^*=1-\Phi(z^*)\qquad\text{and}\qquad Q^*=\mu+\tau h(z^*).
\end{equation}

\begin{proof}[Proof of Lemma~\ref{lem:screening}]
By~\eqref{eq:output}, $\theta$ and $y$ are jointly normal, with $\mathrm{Cov}(\theta,y)=(1-\beta)\sigma_\theta^2$ and $\mathrm{Var}(y)=(1-\beta)^2\sigma_\theta^2+\sigma_\varepsilon^2$. Hence $\that=\mu+[\mathrm{Cov}(\theta,y)/\mathrm{Var}(y)]\,(y-\E[y])$ is normal with mean $\mu$ and variance $\mathrm{Cov}(\theta,y)^2/\mathrm{Var}(y)=\tau^2$, with $\tau$ as in~\eqref{eq:tau}. Since $\tau^2=\sigma_\theta^4/[\sigma_\theta^2+\sigma_\varepsilon^2/(1-\beta)^2]$, $\tau$ is below $\sigma_\theta$ and strictly decreasing in $\beta$. Promoting the fraction $p$ with the highest posterior means is promoting those with $\that\ge\mu+\tau z_p$. By the law of iterated expectations their total ability is $\E[\that\,\mathbf{1}\{\that\ge\mu+\tau z_p\}]=p\mu+\tau\phi(z_p)$, which is $g(p,\tau)$ in~\eqref{eq:g}, and dividing by $p$ gives~\eqref{eq:Q}. Since $\mathrm{d}z_p/\mathrm{d}p=-1/\phi(z_p)$ and $\phi'(z)=-z\phi(z)$,
\begin{equation}\label{eq:gderiv}
g_p=\mu+\tau z_p\qquad\text{and}\qquad g_{pp}=-\frac{\tau}{\phi(z_p)}<0,
\end{equation}
so that $g$ is strictly concave in $p$ and the expected ability of the marginal manager is $\mu+\tau z_p$.
\end{proof}

\begin{proof}[Proof of Proposition~\ref{prop:standard}]
With $g$ as in~\eqref{eq:g}, the Bellman equation of problem~\eqref{eq:problem} is
\[
V(x)=\max_{p\in[0,1],\;x'\in[0,1-px]}\;x'A+\gamma xg(p,\tau)+\delta V(x').
\]
Conjecture $V(x)=v_0+\Lambda x$ with $\Lambda\ge0$. Since $A+\delta\Lambda>0$, the firm sets $x'=1-px$, and the right-hand side equals
\[
A+\delta v_0+\delta\Lambda+x\max_{p\in[0,1]}\bigl[\gamma g(p,\tau)-p(A+\delta\Lambda)\bigr].
\]
Define $\thb$ by $\gamma\thb=A+\delta\Lambda$. By~\eqref{eq:gderiv}, the maximand $\gamma[g(p,\tau)-p\thb]$ is strictly concave in $p$ with first-order condition $\mu+\tau z_p=\thb$, which has the interior solution $p^*=1-\Phi(z^*)$, with $z^*$ as in~\eqref{eq:zstar}. By~\eqref{eq:g} and the definition of $\ell$, the maximized value is $\gamma\tau[\phi(z^*)-z^*p^*]=\gamma\tau\ell(z^*)$. The conjecture is therefore verified if $\Lambda=\gamma\tau\ell((\thb-\mu)/\tau)$ and $v_0=(A+\delta\Lambda)/(1-\delta)=\gamma\thb/(1-\delta)$, which gives~\eqref{eq:value}. Substituting the first condition into the definition of $\thb$ gives~\eqref{eq:fixedpoint}. The function $\thb\mapsto\gamma\thb-A-\delta\gamma\tau\ell((\thb-\mu)/\tau)$ has derivative $\gamma[1+\delta(1-\Phi)]>0$ by~\eqref{eq:lfacts} and ranges over the real line, so~\eqref{eq:fixedpoint} has a unique solution, and $\Lambda>0$ because $\ell>0$. Since the state space is compact and per-period profit is bounded, the Bellman operator is a contraction on the space of bounded functions on $[0,1]$; the affine function above is its unique fixed point and the associated policy is optimal.
\end{proof}

\begin{proof}[Proof of Proposition~\ref{prop:shape}]
Let $\Psi_\delta(z)\equiv z-\delta\ell(z)=[1+\delta(1-\Phi(z))]z-\delta\phi(z)$. Substituting $\thb=\mu+\tau z^*$ (first equality of~\eqref{eq:zstar}) into~\eqref{eq:fixedpoint} gives $\gamma\tau\Psi_\delta(z^*)=A-\gamma\mu$, that is,
\begin{equation}\label{eq:Psi}
\Psi_\delta(z^*)=\kappa\equiv\frac{A-\gamma\mu}{\gamma\tau}.
\end{equation}
Since $\Psi_\delta'(z)=1+\delta[1-\Phi(z)]>0$ by~\eqref{eq:lfacts} and $\Psi_\delta$ ranges over the real line, $z^*$ is unique and strictly increasing in $\kappa$, and $p^*=1-\Phi(z^*)$ is strictly decreasing in $\kappa$. In the following we prove the sub-statements in the Proposition.

(i) By~\eqref{eq:Psi}, $\kappa$ is strictly increasing in $A$.

(ii) If $A>\gamma\mu$ then $\kappa>0$ is strictly decreasing in $\tau$, so $z^*$ falls and $p^*$ rises with $\tau$. The case $A<\gamma\mu$ is symmetric, and if $A=\gamma\mu$ then $\kappa=0$ for all $\tau$. Note also that if $A>\gamma\mu$ then $\Psi_\delta(z^*)=\kappa>0$, which requires $z^*>0$ because $\Psi_\delta(0)=-\delta\phi(0)<0$ and $\Psi_\delta$ is increasing. Hence fewer than half of the workers are promoted in that case.

(iii) By the definition of $A$ in Section~\ref{sec:model}, $\mathrm{d}A/\mathrm{d}\beta=a-\mu$, so that by~\eqref{eq:Psi} the derivative of $\kappa$ with respect to $\beta$ has the sign of $(a-\mu)\tau+(A-\gamma\mu)(-\mathrm{d}\tau/\mathrm{d}\beta)$. By~\eqref{eq:tau}, $-\mathrm{d}\tau/\mathrm{d}\beta=\sigma_\theta^2\sigma_\varepsilon^2/[(1-\beta)^2\sigma_\theta^2+\sigma_\varepsilon^2]^{3/2}$, so that $\tau/(-\mathrm{d}\tau/\mathrm{d}\beta)=(1-\beta)[1+(1-\beta)^2\sigma_\theta^2/\sigma_\varepsilon^2]$. Using $A-\gamma\mu=\beta(a-\mu)-(\gamma-1)\mu$, the derivative of $\kappa$ therefore has the sign of
\[
(a-\mu)(1-\beta)\Bigl[1+(1-\beta)^2\frac{\sigma_\theta^2}{\sigma_\varepsilon^2}\Bigr]+\beta(a-\mu)-(\gamma-1)\mu=(a-\mu)(1-\beta)^3\frac{\sigma_\theta^2}{\sigma_\varepsilon^2}-(\gamma\mu-a).
\]
Dividing by $a-\mu>0$ gives~\eqref{eq:ratio}. The left-hand side of~\eqref{eq:ratio} is positive and strictly decreasing in $\beta$. If $\gamma\mu\le a$, the right-hand side is not positive and the condition holds for every $\beta$. If $\gamma\mu>a$, it holds if and only if $(1-\beta)^3>[(\gamma\mu-a)/(a-\mu)]\sigma_\varepsilon^2/\sigma_\theta^2$, that is, if and only if $\beta$ is below a threshold, which is zero when the right-hand side of this inequality is at least one. Note that $A>\gamma\mu$ implies $\gamma\mu<a$, because $A<a$, so that the condition holds whenever an untested worker produces more in the lower tier. Finally, the derivatives of $(\gamma\mu-a)/(a-\mu)$ with respect to $a$, $\mu$ and $\gamma$ are $-(\gamma-1)\mu/(a-\mu)^2$, $(\gamma-1)a/(a-\mu)^2$ and $\mu/(a-\mu)$. When $\gamma\mu>a$ we have $\gamma>1$, because $a>\mu$, so that the ratio is then decreasing in $a$ and increasing in $\mu$ and in $\gamma$.
\end{proof}

\begin{proof}[Proof of Proposition~\ref{prop:quality}]
(i) Recall that $Q^*=\mu+\tau h(z^*)$ by~\eqref{eq:zstar} and that $\Psi_\delta(z^*)=\kappa$ by~\eqref{eq:Psi}. An increase in $A$ raises $\kappa$. Because $\Psi_\delta$ is strictly increasing, $z^*$ rises, and because $h$ is strictly increasing by~\eqref{eq:hfacts}, $Q^*$ rises.

(ii) Consider a fall in $\tau$. If $A\le\gamma\mu$, then $\kappa\le0$ weakly falls, so $z^*$ weakly falls; since $h$ is positive and increasing by~\eqref{eq:hfacts}, $\tau h(z^*)$ falls strictly. If $A>\gamma\mu$, write~\eqref{eq:Psi} as $\tau=d/\Psi_\delta(z^*)$ with $d\equiv(A-\gamma\mu)/\gamma>0$, so that
\[
Q^*-\mu=d\,S(z^*),\qquad S(z)\equiv\frac{h(z)}{\Psi_\delta(z)} .
\]
A fall in $\tau$ raises $\kappa>0$ and hence $z^*$, so it suffices to show that $S$ is strictly decreasing on $\{z:\Psi_\delta(z)>0\}$. On this set $z>0$: by the definition of $\Psi_\delta$, the inequality $\Psi_\delta(z)>0$ says that $[1+\delta(1-\Phi(z))]z>\delta\phi(z)>0$, and the term in square brackets is positive. Let $q\equiv1+\delta[1-\Phi(z)]$, so that $\Psi_\delta(z)=qz-\delta\phi(z)$ and $\Psi_\delta'(z)=q$. The sign of $S'(z)$ is that of $h'(z)\Psi_\delta(z)-h(z)\Psi_\delta'(z)$. Substituting these two expressions and $h'(z)=h(z)[h(z)-z]$ from~\eqref{eq:hfacts}, we obtain
\[
h'(z)\Psi_\delta(z)-h(z)\Psi_\delta'(z)=h(z)\bigl\{[h(z)-z]\,[qz-\delta\phi(z)]-q\bigr\}<h(z)\,q\,\bigl\{z[h(z)-z]-1\bigr\}<0,
\]
where the first inequality drops the term $-\delta\phi(z)[h(z)-z]$, which is negative because $h(z)>z$ by~\eqref{eq:hfacts}, and the second uses~\eqref{eq:gordon}. 

(iii) By~\eqref{eq:zstar}, $Q^*=\mu+\tau h((\thb-\mu)/\tau)$. Its derivative with respect to $\thb$ is $h'(z^*)$, and its derivative with respect to $\tau$ at a given $\thb$ is $h(z^*)-z^*h'(z^*)$. By the proof of Proposition~\ref{prop:value}, $\mathrm{d}\thb/\mathrm{d}\beta=[(a-\mu)/\gamma+\delta\phi(z^*)\,\mathrm{d}\tau/\mathrm{d}\beta]/(1+\delta p^*)$. Hence
\[
\frac{\mathrm{d}Q^*}{\mathrm{d}\beta}=\frac{h'(z^*)}{1+\delta p^*}\Bigl\{\frac{a-\mu}{\gamma}+\frac{\mathrm{d}\tau}{\mathrm{d}\beta}\Bigl[\delta\phi(z^*)+(1+\delta p^*)\Bigl(\frac{h(z^*)}{h'(z^*)}-z^*\Bigr)\Bigr]\Bigr\}.
\]
Since $h'=h(h-z)>0$ by~\eqref{eq:hfacts} and $h(z^*)-z^*=(Q^*-\thb)/\tau$ by~\eqref{eq:zstar}, we have $h(z^*)/h'(z^*)=\tau/(Q^*-\thb)$, which gives~\eqref{eq:qualitybeta}. The term $\tau/(Q^*-\thb)-z^*=1/[h(z^*)-z^*]-z^*$ is positive: this is immediate if $z^*\le0$, and it follows from~\eqref{eq:gordon} if $z^*>0$. Finally, the term in square brackets in~\eqref{eq:qualitybeta} is $C(z^*)$, where $C(z)\equiv\delta\phi(z)+[1+\delta(1-\Phi(z))]R(z)$ and $R(z)\equiv1/[h(z)-z]-z$. We show that $R'<0$, which is equivalent to the strict convexity of the hazard rate $h$. Since $h(z)-z=\ell(z)/[1-\Phi(z)]$ by the definitions of $h$ and $\ell$, we have $R(z)=N(z)/\ell(z)$, where $N(z)\equiv(1+z^2)[1-\Phi(z)]-z\phi(z)$. Now $N'=-2\ell<0$ and $\ell'=-(1-\Phi)<0$ by~\eqref{eq:lfacts}, and both functions vanish as $z\to\infty$, so that $N(z)=2\int_z^\infty\ell(t)\,\mathrm{d}t>0$ and $\ell(z)=\int_z^\infty[1-\Phi(t)]\,\mathrm{d}t$. The ratio $\ell/(1-\Phi)=h-z$ is strictly decreasing: its derivative is $h'-1=-[(1-\Phi)^2-\phi\ell]/(1-\Phi)^2$, and the function $(1-\Phi)^2-\phi\ell$ is positive because it has the derivative $-\phi N<0$ and vanishes as $z\to\infty$. Hence $\ell(t)<[1-\Phi(t)]\,\ell(z)/[1-\Phi(z)]$ for all $t>z$, and integrating over $t$ gives $N(z)<2\ell(z)^2/[1-\Phi(z)]$. Therefore $R'=(N'\ell-N\ell')/\ell^2=[N(1-\Phi)-2\ell^2]/\ell^2<0$. Using $z+R(z)=1/[h(z)-z]$, we obtain $C'(z)=-\delta\phi(z)/[h(z)-z]+[1+\delta(1-\Phi(z))]R'(z)<0$. By~\eqref{eq:Psi}, $z^*$ is strictly increasing in $A$ and strictly decreasing in $\gamma$, and by~\eqref{eq:tau} $\mathrm{d}\tau/\mathrm{d}\beta$ depends on neither. Hence the right-hand side of~\eqref{eq:qualitybeta}, $\gamma(-\mathrm{d}\tau/\mathrm{d}\beta)C(z^*)$, is strictly increasing in $\gamma$ and strictly decreasing in $A$.
\end{proof}

\begin{proof}[Proof of Proposition~\ref{prop:value}]
(i) Differentiating~\eqref{eq:fixedpoint}, and using $\partial[\tau\ell((\thb-\mu)/\tau)]/\partial\tau=\ell(z)-z\ell'(z)=\phi(z)$ from~\eqref{eq:lfacts}, we obtain $\partial\thb/\partial A=1/[\gamma(1+\delta p^*)]>0$ and $\partial\thb/\partial\tau=\delta\phi(z^*)/(1+\delta p^*)>0$. By~\eqref{eq:value} the value of the firm is increasing in $\thb$ for any pool, since its derivative with respect to $\thb$ is $\gamma[1/(1-\delta)-(1-\Phi(z^*))x]>0$, and at a given standard it is weakly increasing in the precision with which the pool was screened, since $\partial\Lambda/\partial\tau=\gamma\phi(z^*)$. Hence $V(x)$ is strictly increasing in $A$ and in $\tau$ for every $x$, and a firm whose pool produced before a change in technology, so that the change affects $V(x)$ only through the standard, gains if and only if the standard rises. An increase in $\beta$ changes $A$ at the rate $a-\mu$ and $\tau$ at the rate $\mathrm{d}\tau/\mathrm{d}\beta$, so the derivative of $\thb$ with respect to $\beta$ has the sign of $a-\mu+\delta\gamma\phi(z^*)\,\mathrm{d}\tau/\mathrm{d}\beta$, which gives~\eqref{eq:marginal}. The expression for $\mathrm{d}\tau/\mathrm{d}\beta$ follows from~\eqref{eq:tau}, and it is increasing in $\beta$ in absolute value.

(ii) In a steady state the pool is $1/(1+p^*)$, so that the firm hires $1/(1+p^*)$ young workers, employs $p^*/(1+p^*)$ managers, and earns $\pi=[A+\gamma g(p^*,\tau)]/(1+p^*)$ per period, with $g$ as in~\eqref{eq:g}. Since $\gamma g(p^*,\tau)=\gamma p^*\thb+\gamma\tau[\phi(z^*)-z^*p^*]=\gamma p^*\thb+\Lambda$ and $A=\gamma\thb-\delta\Lambda$ by~\eqref{eq:fixedpoint}, we have $\pi=\gamma\thb+(1-\delta)\Lambda/(1+p^*)$. Substituting $\thb=\mu+\tau z^*$ from~\eqref{eq:zstar} and $\Lambda=\gamma\tau\ell(z^*)$ from~\eqref{eq:fixedpoint} gives $\pi=\gamma\mu+\gamma\tau G(z^*)$, where
\[
G(z)\equiv z+\frac{(1-\delta)\ell(z)}{2-\Phi(z)},\qquad G'(z)=\frac{1+\delta[1-\Phi(z)]}{2-\Phi(z)}+\frac{(1-\delta)\ell(z)\phi(z)}{[2-\Phi(z)]^2}>0,
\]
using~\eqref{eq:lfacts}. By~\eqref{eq:Psi}, $\Psi_\delta(z^*)=\kappa$ with $\Psi_\delta(z)=z-\delta\ell(z)$, $\Psi_\delta'(z^*)=1+\delta p^*$ and $\kappa=(A-\gamma\mu)/(\gamma\tau)$. Differentiating with respect to $\beta$,
\[
\gamma\tau\,\frac{\mathrm{d}z^*}{\mathrm{d}\beta}=\frac{1}{1+\delta p^*}\Bigl[a-\mu+\gamma\bigl(z^*-\delta\ell(z^*)\bigr)\Bigl(-\frac{\mathrm{d}\tau}{\mathrm{d}\beta}\Bigr)\Bigr].
\]
Hence $\mathrm{d}\pi/\mathrm{d}\beta=-\gamma G(z^*)(-\mathrm{d}\tau/\mathrm{d}\beta)+G'(z^*)\,\gamma\tau\,\mathrm{d}z^*/\mathrm{d}\beta$ is positive if and only if
\[
a-\mu\;>\;\gamma\Bigl(-\frac{\mathrm{d}\tau}{\mathrm{d}\beta}\Bigr)\Bigl[\frac{(1+\delta p^*)G(z^*)}{G'(z^*)}-z^*+\delta\ell(z^*)\Bigr].
\]
Using $\ell(z)+z[1-\Phi(z)]=\phi(z)$ twice, the term in square brackets equals $[\delta+(1-\delta)\omega]\phi(z^*)$ with
\[
\omega\equiv\frac{(1+\delta p^*)\bigl[1+p^*-z^*\ell(z^*)\bigr]}{(1+\delta p^*)(1+p^*)+(1-\delta)\ell(z^*)\phi(z^*)},
\]
which gives~\eqref{eq:longrun}. We have $\omega>0$ because $\ell>0$ by~\eqref{eq:lfacts} and $z\ell(z)<1$ for all $z$: this is immediate if $z\le0$, and if $z>0$ then $z\ell(z)<z\phi(z)\le\phi(1)<1$. Since $\omega>0$, $\phi>0$ and $-\mathrm{d}\tau/\mathrm{d}\beta>0$, the right-hand side of~\eqref{eq:longrun} strictly exceeds that of~\eqref{eq:marginal} for $\delta<1$, which proves the last statement: the converse fails when $a-\mu$ lies between the two right-hand sides, which do not depend on $a$ at $\beta=0$, where $A=\mu$.

(iii) Since $p^*=1-\Phi(z^*)$, the quantities $z^*$, $\phi(z^*)$, $\ell(z^*)$ and hence $\omega$ are functions of $p^*$ and $\delta$ only, and the firm promotes at most half of its workers if and only if $z^*\ge0$. By~\eqref{eq:Psi}, $z^*$ is strictly increasing in $\kappa=(A/\gamma-\mu)/\tau$, and hence strictly increasing in $A$ and strictly decreasing in $\gamma$. It therefore suffices to show that $\phi(z)$ and $\omega(z)\phi(z)$ are strictly decreasing in $z$ for $z\ge0$. This is immediate for $\phi$. Write $p\equiv1-\Phi(z)$ and
\[
\omega(z)\phi(z)=\frac{\phi(z)\,[1+p-z\ell(z)]}{1+p+c(z)},\qquad c(z)\equiv\frac{(1-\delta)\ell(z)\phi(z)}{1+\delta p}\ge0.
\]
Since the derivative of $1+p-z\ell(z)$ is $-2\ell(z)$, the logarithmic derivative of $\omega\phi$ is
\[
-z-\frac{2\ell}{1+p-z\ell}+\frac{\phi-c'}{1+p+c}\;\le\;\frac{-z(1+p)-2\ell+\phi+|c'|}{1+p}=\frac{-z(1-p)-\phi+|c'|}{1+p},
\]
where the inequality uses $z\ell\ge0$ and $c\ge0$, and the equality uses $\ell=\phi-zp$. Finally $c'=(1-\delta)[-(p+z\ell)\phi/(1+\delta p)+\delta\ell\phi^2/(1+\delta p)^2]$ is the sum of two terms of opposite signs, so that $|c'|\le\phi\max\{p+z\ell,\ell\phi\}<\phi$, because $p\le1/2$, $z\ell(z)\le z\phi(z)\le\phi(1)<1/4$ and $\ell\phi\le\phi(0)^2<1/4$ for $z\ge0$. Hence the logarithmic derivative is negative.
\end{proof}

\bibliographystyle{aer}
\bibliography{references}

\clearpage
\section{Online Appendix: Complementary Tiers}\label{sec:mult}
\setcounter{proposition}{0}\renewcommand{\theproposition}{B.\arabic{proposition}}\def\theHproposition{B.\arabic{proposition}}
\setcounter{equation}{0}\renewcommand{\theequation}{B.\arabic{equation}}\def\theHequation{B.\arabic{equation}}
\setcounter{figure}{0}\renewcommand{\thefigure}{B.\arabic{figure}}\def\theHfigure{B.\arabic{figure}}

In many organizations the two tiers complement each other. Managers direct, coordinate and leverage the work of the lower tier, so that the contribution of one tier depends on the other. We capture this with the multiplicative technology $Y=LM$. The firm's problem is then no longer linear in the pool of screened workers. The optimal promotion rate in a given period depends on the pool that the firm holds, and it has no closed form. Here we focus instead on the steady state: with promotion rate $p$ in the steady state there are $1/(1+p)$ workers, so that $L=A/(1+p)$, $M=\gamma pQ(p,\tau)/(1+p)$, and long-run profit is
\begin{equation}\label{eq:mult}
Y(p)=\frac{A\,\gamma\,pQ(p,\tau)}{(1+p)^2}.
\end{equation}
\begin{proposition}[Complements]\label{prop:mult}
With complementary tiers, in a steady state the optimal promotion rate is $p^C$, the unique solution to
\begin{equation}\label{eq:focmult}
(1+\delta p)(\mu+\tau z_p)=(1+\delta)\,pQ(p,\tau),
\end{equation}
which exceeds $0.29$.
\begin{enumerate}
\item[(i)] $p^C$ does not depend on $a$ or $\gamma$, and depends on $\beta$ only through $\tau$.
\item[(ii)] $p^C$ is strictly decreasing in $\tau$, with $p^C\to1$ as $\tau\to0$. Hence every AI improvement raises the ratio of managers to workers.
\item[(iii)] Manager quality $Q(p^C,\tau)$ is strictly increasing in $\tau$. Hence every AI improvement lowers manager quality.
\item[(iv)] Long-run profit: an AI improvement raises long-run profit if and only if, at $p=p^C$,
\begin{equation}\label{eq:marginalmult}
\frac{a-\mu}{A}\;>\;\frac{\phi(z_p)}{pQ(p,\tau)}\Bigl(-\frac{\mathrm{d}\tau}{\mathrm{d}\beta}\Bigr)+\frac{(1-\delta)(1-p)}{(1+\delta p)(1+p)}\,\frac{\mathrm{d}p^C}{\mathrm{d}\beta}.
\end{equation}
The last term is positive, and it vanishes as $\delta\to1$.
\end{enumerate}
\end{proposition}

As $\delta\to1$, condition~\eqref{eq:focmult} becomes $(1+p)(\mu+\tau z_p)=2pQ(p,\tau)$, which is the first-order condition for maximizing long-run profit~\eqref{eq:mult}: a patient firm chooses the promotion rate that maximizes long-run profit. A firm that discounts the future promotes more than this, because part of the cost of promoting a worker today, a smaller pool to promote from in the next period, lies in the future. The proposition describes the steady state. We do not have a proof that the firm converges to it from every pool, but it does in all the numerical solutions that we have computed.

Two things change relative to the main model, in which output is additive. First, the production channel no longer affects the structure of the organization. In~\eqref{eq:mult} the productivity of workers multiplies the output of the whole organization and therefore does not affect how positions should be divided between the tiers. AI changes the shape of the organization only by weakening screening. Second, the screening channel has an unambiguous sign, opposite to the one that it has in the main model when an untested worker produces more in the lower tier (Proposition~\ref{prop:shape}). Under complementarity the firm needs managerial input, and what matters is its total amount, $M$. When selection becomes less effective, the firm obtains a given amount of managerial input more cheaply through numbers than through selectivity. It therefore promotes a larger share of each cohort, and hires smaller cohorts.

This prediction is of some interest in light of the evidence that AI adoption is associated with fewer junior positions \citep{brynjolfsson2025canaries,hosseini2025seniority}. In our model the lower tier can shrink even though AI does not substitute for workers at all: junior positions lose part of their value as a screening device, and the firm reallocates positions to the upper tier. This differs from the training channel of \citet{friebel2026pyramids}, in which an increase in productivity reduces junior hiring during the transition but leaves the long-run ratio of juniors to seniors unchanged.

Part (iv) is the counterpart of part (ii) of Proposition~\ref{prop:value}. Because output is a product, what matters is the proportional gain in the output of the average worker, on the left, against the proportional loss in managerial input, the first term on the right. The second term arises because a firm that discounts the future promotes more of its workers than would maximize long-run profit, and AI makes it promote more still.

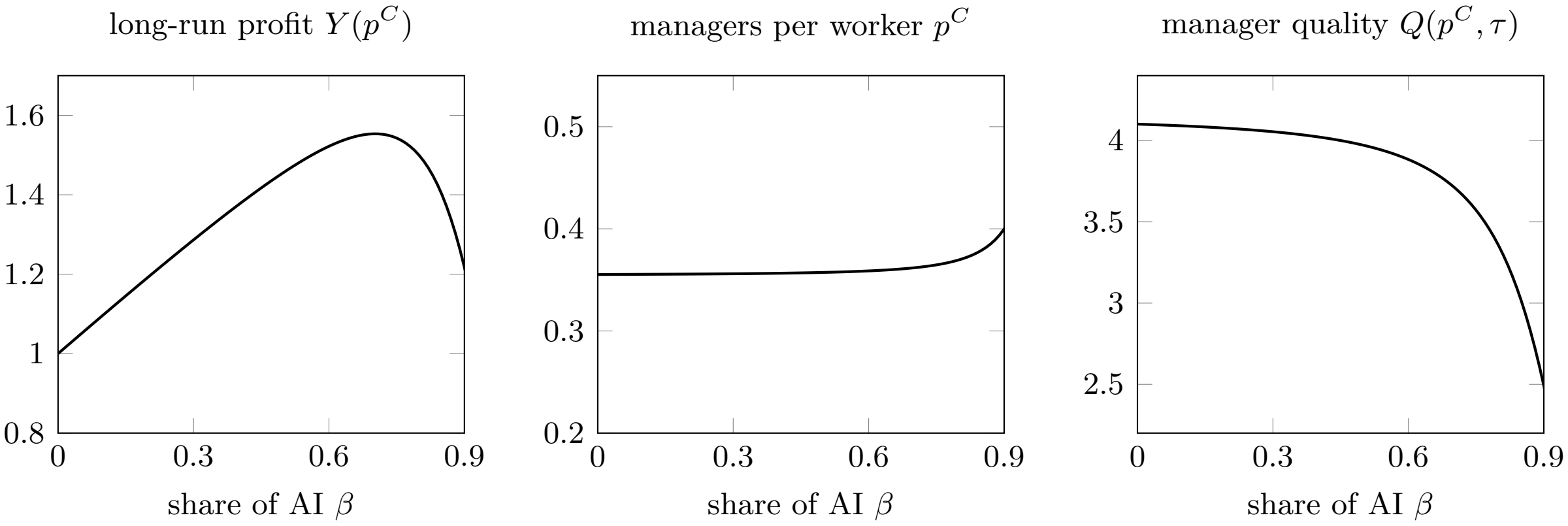
\begin{figure}[!htb]
\centering
\begin{tikzpicture}
\begin{groupplot}[
  group style={group size=3 by 1, horizontal sep=1.35cm},
  width=0.345\textwidth, height=5.2cm,
  xlabel={share of AI $\beta$}, xmin=0, xmax=0.9, xtick={0,0.3,0.6,0.9},
  tick label style={font=\footnotesize}, label style={font=\footnotesize}, title style={font=\footnotesize},
]
\nextgroupplot[title={long-run profit~$Y(p^C)$}, ymin=0.8, ymax=1.7]
\addplot[thick] table[x=beta,y=Y]{\datsharemult};
\nextgroupplot[title={managers per worker~$p^C$}, ymin=0.2, ymax=0.55]
\addplot[thick] table[x=beta,y=p]{\datsharemult};
\nextgroupplot[title={manager quality~$Q(p^C,\tau)$}, ymin=2.2, ymax=4.4]
\addplot[thick] table[x=beta,y=Q]{\datsharemult};
\end{groupplot}
\end{tikzpicture}
\caption{Complementary tiers: long-run profit, the ratio of managers to workers and manager quality as functions of the share of AI. Long-run profit is profit per period in the steady state, relative to its level at $\beta=0$. Parameters as in Figure~\ref{fig:share}; the ratio and manager quality do not depend on $a$ or $\gamma$.}
\label{fig:sharemult}
\end{figure}

The two technologies also differ in magnitude. Because the output of each tier multiplies that of the other, both channels typically have a larger effect on profit than in the main model. In our example, at a share of AI of 50 percent, a one percent loss in the precision of screening lowers long-run profit by about $0.75$ percent, against $0.38$ percent in the main model, and a one percent gain in the output of the average worker raises it by one percent, against $0.49$ percent. The stakes of AI are therefore higher in both directions. Figure~\ref{fig:sharemult} shows the same firm as Figure~\ref{fig:share} under complementary tiers. The ratio of managers to workers rises with the share of AI, slowly at first and then quickly, manager quality falls, and long-run profit is highest when AI accounts for 70 percent of output.

\paragraph{Transition and human capital.} With complementary tiers the firm's problem has no closed-form solution away from the steady state. Its numerical solution shows the same patterns as in Sections~\ref{sec:adoption} and~\ref{sec:hc}. For the two examples of Figure~\ref{fig:transition}, with $\delta=0.9$ profit rises by 14 and 28 percent in the adoption period, because managers are still drawn from the pool that was screened before, and it then settles at 7 percent above and 16 percent below its initial level. The one difference is in the adoption period itself. With complementary tiers the firm promotes a larger fraction of the pool that it inherits, because the young workers whom it would hire instead will be screened less well. Manager quality therefore falls slightly in that period, from $3.97$ to $3.95$ and $3.86$ in the two examples, before it falls further one period later. In the main model it rises in the adoption period with moderate use, from $3.94$ to $4.00$, and falls only with heavy use, to $3.91$. When workers invest as in Section~\ref{sec:hc}, investment falls with the share of AI, from $0.85$ at a share of 50 percent to $0.46$ at a share of 90 percent, and the share that maximizes long-run profit falls from 70 to 66 percent.

\begin{proof}[Proof of Proposition~\ref{prop:mult}]
We use the notation of Appendix~\ref{sec:proofs}, in particular $g$ in~\eqref{eq:g} and its derivatives in~\eqref{eq:gderiv}. A firm with pool $x$ that promotes the fraction $p$ hires $x'=1-px$ young workers, who form its next pool, and earns $F(x,x')\equiv A\gamma\,x'\,m(x,x')$ in the period, where $m(x,x')\equiv x\,g((1-x')/x,\tau)$ is the total ability of its managers. Consider a steady state with pool $x$ and promotion rate $p\in(0,1)$, so that $x=1/(1+p)$. The firm can hire $x+\epsilon$ young workers in one period and return to the pool $x$ in the next, for $\epsilon$ of either sign and small. Since it does not gain from doing so, $F_2(x,x)+\delta F_1(x,x)=0$. We have $\partial m/\partial x'=-g_p$ and $\partial m/\partial x=g-pg_p$, so that $F_2=A\gamma[xg-x'g_p]$ and $F_1=A\gamma x'[g-pg_p]$, and at $x'=x$
\[
F_2+\delta F_1=-A\gamma x\,D(p),\qquad D(p)\equiv(1+\delta p)g_p-(1+\delta)g=\mu(1-p)+\tau\bigl[(1+\delta p)z_p-(1+\delta)\phi(z_p)\bigr].
\]
Since $g_p=\mu+\tau z_p$ by~\eqref{eq:gderiv} and $g=pQ$ by~\eqref{eq:g}, the condition $D(p)=0$ is~\eqref{eq:focmult}. We have $D'(p)=(1+\delta p)g_{pp}-g_p=-\mu-\tau[z_p+(1+\delta p)/\phi(z_p)]$. The term in brackets is positive: this is immediate if $z_p\ge0$, and if $z_p<0$ it follows from $1/\phi(z)=\sqrt{2\pi}e^{z^2/2}\ge\sqrt{2\pi}(1+z^2/2)>|z|$. Hence $D$ is strictly decreasing. Moreover $D(p)\to+\infty$ as $p\to0$ and $D(p)\to-\infty$ as $p\to1$, so $D$ has a unique root $p^C\in(0,1)$. No steady state has $p=0$, which yields no profit, or $p=1$: since $-D(p)\to+\infty$ as $p\to1$, a firm that promotes all of its workers gains by promoting slightly fewer in one period. Hence the promotion rate in a steady state is $p^C$. Conversely, a firm with the pool $x^C\equiv1/(1+p^C)$ finds it optimal to keep it. Let $d\equiv g_p(p^C,\tau)$, which is positive because $(1+\delta p^C)d=(1+\delta)g(p^C,\tau)>0$ by $D(p^C)=0$. For the same reason $g(p^C,\tau)-p^Cd=kd$ with $k\equiv(1-p^C)/(1+\delta)$, so that $g(p,\tau)\le d\,(k+p)$ for every $p$ because $g$ is concave. With $p=(1-x')/x$ this gives $F(x,x')\le A\gamma d\,x'(1-x'+kx)$, with equality at $x=x'=x^C$. Take any path of pools $x_t$ with $x_0=x^C$ and let $\epsilon_t\equiv x_t-x^C$. Then $x_{t+1}(1-x_{t+1}+kx_t)$ equals its value at $x_t=x_{t+1}=x^C$ plus $(1-2x^C+kx^C)\epsilon_{t+1}+kx^C\epsilon_t-\epsilon_{t+1}^2+k\epsilon_t\epsilon_{t+1}$. In the discounted sum over $t\ge0$ the linear terms cancel, because $\epsilon_0=0$ and the coefficient of $\epsilon_{t+1}$ is $\delta^t[1-2x^C+(1+\delta)kx^C]=\delta^t[1-(1+p^C)x^C]=0$. Since $\epsilon_t\epsilon_{t+1}\le(\epsilon_t^2+\epsilon_{t+1}^2)/2$, the remaining terms sum to at most $-[1-(1+\delta)k/2]\sum_{t\ge0}\delta^t\epsilon_{t+1}^2=-[(1+p^C)/2]\sum_{t\ge0}\delta^t\epsilon_{t+1}^2$. Hence every other path yields strictly less than keeping the pool $x^C$. Let $\hat p$ solve $(1+\delta p)z_p=(1+\delta)\phi(z_p)$. At $\hat p$ the bracket in $D$ vanishes, so $D(\hat p)=\mu(1-\hat p)>0$ and $p^C>\hat p$. The bracket is decreasing in $\delta$, because its derivative with respect to $\delta$ is $pz_p-\phi(z_p)=-\ell(z_p)<0$ by~\eqref{eq:lfacts}, and it is decreasing in $p$. Hence $\hat p$ is decreasing in $\delta$ and is at least its value at $\delta=1$, which is approximately $0.297$.

(i) $D$ depends on technology only through $\tau$ and does not depend on $\gamma$. (ii) Evaluated at $p=p^C$, $\partial D/\partial\tau=(1+\delta p)z_p-(1+\delta)\phi(z_p)=-\mu(1-p)/\tau<0$. Since $D'<0$, $p^C$ is strictly decreasing in $\tau$. For any fixed $p<1$, $D(p)\to\mu(1-p)>0$ as $\tau\to0$, so $p^C\to1$. (iii) A fall in $\tau$ raises $p^C$ by (ii) and thus lowers $z_p$ and, by~\eqref{eq:hfacts}, $h(z_p)$; hence $Q=\mu+\tau h(z_p)$, which is~\eqref{eq:Q}, falls. The statements about AI in (ii) and (iii) follow because an AI improvement lowers $\tau$. (iv) By~\eqref{eq:mult}, long-run profit is $Y=A\gamma g(p^C,\tau)/(1+p^C)^2$. By~\eqref{eq:focmult}, $g_p/g-2/(1+p)=(1+\delta)/(1+\delta p)-2/(1+p)=-(1-\delta)(1-p)/[(1+\delta p)(1+p)]$ at $p=p^C$. Using $\partial g/\partial\tau=\phi(z_p)$ from~\eqref{eq:g}, the derivative of $\log Y$ with respect to $\beta$ is therefore
\[
\frac{a-\mu}{A}+\frac{\phi(z_p)}{g(p,\tau)}\frac{\mathrm{d}\tau}{\mathrm{d}\beta}-\frac{(1-\delta)(1-p)}{(1+\delta p)(1+p)}\,\frac{\mathrm{d}p^C}{\mathrm{d}\beta}
\]
at $p=p^C$, which is positive if and only if~\eqref{eq:marginalmult} holds. By (ii), $\mathrm{d}p^C/\mathrm{d}\beta>0$, so the last term in~\eqref{eq:marginalmult} is positive.
\end{proof}

\section{Online Appendix: Transition}\label{sec:transitionapp}
\setcounter{proposition}{0}\renewcommand{\theproposition}{C.\arabic{proposition}}\def\theHproposition{C.\arabic{proposition}}
\setcounter{equation}{0}\renewcommand{\theequation}{C.\arabic{equation}}\def\theHequation{C.\arabic{equation}}
\setcounter{figure}{0}\renewcommand{\thefigure}{C.\arabic{figure}}\def\theHfigure{C.\arabic{figure}}

This appendix states and proves the results on the transition that Section~\ref{sec:adoption} describes. Suppose that the firm is in the steady state with a share $\beta_0$ of AI and that, unexpectedly, from period $0$ onward its young workers produce with a higher share $\beta_1>\beta_0$. Let $(A_0,\tau_0)$ and $(A_1,\tau_1)$ denote the corresponding output of the average worker and precision of screening, so that $A_1>A_0$ and $\tau_1<\tau_0$, and let $\thb_0$ and $\thb_1$ denote the corresponding promotion standards of Proposition~\ref{prop:standard}. The pool inherited in period $0$ was screened with the lower share of AI $\beta_0$. We call period $0$ the adoption period.

\begin{proposition}[Transition]\label{prop:transition}
From period $0$ onward the promotion standard is $\thb_1$.
\begin{enumerate}
\item[(i)] Managers per worker: in the adoption period the ratio of managers to workers is higher than before adoption if and only if the gain in the output of the average worker is smaller than the discounted loss in the option value of a screened worker,
\begin{equation}\label{eq:ratiopath}
(\beta_1-\beta_0)(a-\mu)\;<\;\delta\bigl[\Lambda(\tau_0,\thb_0)-\Lambda(\tau_1,\thb_0)\bigr],
\end{equation}
where $\Lambda(\tau,\thb)\equiv\gamma\tau\ell((\thb-\mu)/\tau)$ is the option value of a worker screened with precision $\tau$ when the standard is $\thb$. From period $1$ onward it converges to its long-run level $p^*_1$, the promotion rate at the share $\beta_1$, which is lower than before adoption whenever $\gamma\mu\le a$.
\item[(ii)] Profit: profit per period is higher in the adoption period than before adoption. From period $1$ onward it converges to its long-run level, which is lower than before adoption if and only if
\begin{equation}\label{eq:profitpath}
\gamma\thb_1+\frac{(1-\delta)\Lambda_1}{1+p^*_1}\;<\;\gamma\thb_0+\frac{(1-\delta)\Lambda_0}{1+p^*_0},
\end{equation}
where $\Lambda_j$ and $p^*_j$ denote the option value of a screened worker and the promotion rate at the share $\beta_j$.\footnote{For a small increase in the share of AI, this is the case if the inequality in~\eqref{eq:longrun} is reversed.} Condition~\eqref{eq:profitpath} holds for every share $\beta_1$ high enough if long-run profit before adoption exceeds $\max\{a,(a+\gamma\mu)/2\}$.
\end{enumerate}
\end{proposition}

The standard adjusts at once, because it reflects the value of a position after the adoption. The quality of screening adjusts with a lag of one generation, because the managers of period $0$ are drawn from the last cohort that was screened with the lower share of AI. In the adoption period the firm thus combines the productivity of AI in the lower tier with managers selected under the old, more informative, regime. Manager quality in that period changes only through the standard: it rises if the standard rises and falls if the standard falls. The loss of selection from weaker screening, the second term in~\eqref{eq:qualitybeta}, arrives only in period $1$.

Part (i) follows from this timing. In the adoption period the firm applies the new standard to the old pool. Both sides of~\eqref{eq:ratiopath} are evaluated at the standard that the firm used before: the left-hand side is what a young worker gains in output, and the right-hand side is what she loses in option value because she will be screened less precisely. If the loss is larger, a position filled by a young worker is worth less than before. The standard falls, the firm promotes more of the pool that it inherits, and it hires fewer young workers: the organization becomes more top-heavy. A condition on primitives alone is available in the other direction. Because the density of workers at the standard is at most $\phi(0)$, the ratio falls in the adoption period whenever $a-\mu\ge\delta\gamma\phi(0)\,\sigma_\theta^2\sigma_\varepsilon^2/[(1-\beta_1)^2\sigma_\theta^2+\sigma_\varepsilon^2]^{3/2}$, that is, whenever the technology is good enough, results at the top depend little on ability, or the new share of AI is not too high. From the next period on the pool is screened with the higher share of AI, and the ratio of managers to workers moves toward its long-run level. In a process-driven organization that level is lower than before (Proposition~\ref{prop:shape}), so that, when~\eqref{eq:ratiopath} holds, the ratio moves at first in the opposite direction to its long-run change. A snapshot taken in the first years of adoption, such as the recent evidence of fewer junior positions, need not indicate the shape that the organization will eventually take.

Part (ii) is about what an observer sees. In the adoption period profit always rises, whatever the long-run effect of AI: the firm has the higher output of its young workers, and it still draws its managers from a pool that was screened with less AI. The loss of screening reaches profit one period later. An evaluation of AI based on the adoption period therefore shows a gain even when AI lowers long-run profit, which by Proposition~\ref{prop:value} is the case when the gain in worker output is small relative to the loss of screening. The last statement of part (ii) compares the firm with what the technology would earn on its own. When AI does all of the work, nothing can be learned about workers, and the firm either promotes no one, so that every position yields $a$, or promotes everyone, so that half of its positions yield $a$ and half $\gamma\mu$. Full use of AI therefore lowers long-run profit exactly when the firm earned more than this before adoption, that is, when screening was worth more to it than the gain in output.

\begin{proof}[Proof of Proposition~\ref{prop:transition}]
We use the notation of Appendix~\ref{sec:proofs}. From period $0$ onward the state is the pool $x$ and the precision $\tau_x\in\{\tau_0,\tau_1\}$ with which it was screened, and every later pool is screened with precision $\tau_1$. Conjecture $V(x,\tau_x)=v_0+\Lambda(\tau_x,\thb_1)x$. Proceeding as in the proof of Proposition~\ref{prop:standard}, the Bellman equation becomes
\[
V(x,\tau_x)=A_1+\delta\Lambda(\tau_1,\thb_1)+\delta v_0+x\max_{p}\Bigl\{\gamma g(p,\tau_x)-p\bigl[A_1+\delta\Lambda(\tau_1,\thb_1)\bigr]\Bigr\}.
\]
Since $\gamma\thb_1=A_1+\delta\Lambda(\tau_1,\thb_1)$ by~\eqref{eq:fixedpoint}, the maximand is $\gamma[g(p,\tau_x)-p\thb_1]$, whose maximum is $\Lambda(\tau_x,\thb_1)$, and the conjecture is verified with $v_0=\gamma\thb_1/(1-\delta)$. A pool screened with precision $\tau_x$ is therefore promoted according to $\mu+\tau_xz_p=\thb_1$. As in~\eqref{eq:value}, a firm that inherits a pool $x$ screened with precision $\tau_0$ has value $\gamma\thb/(1-\delta)+\Lambda(\tau_0,\thb)x$ at $\thb=\thb_0$ if it keeps the lower share of AI and at $\thb=\thb_1$ if it moves to the higher one, and the derivative of this expression with respect to $\thb$ is $\gamma[1/(1-\delta)-(1-\Phi((\thb-\mu)/\tau_0))x]>0$ by~\eqref{eq:lfacts}. Hence $\thb_1>\thb_0$ is equivalent to a higher value of the firm for any inherited pool.

(i) Before adoption the pool is $x_0=1/(1+p^*_0)$, the firm employs $p^*_0x_0$ managers and hires $1-p^*_0x_0=x_0$ young workers, so that the ratio of managers to workers is $p^*_0$. In the adoption period it promotes the fraction $p^{\mathrm{ad}}\equiv1-\Phi((\thb_1-\mu)/\tau_0)$ of this pool and hires $1-p^{\mathrm{ad}}x_0$ young workers, so that the ratio is $p^{\mathrm{ad}}/(1+p^*_0-p^{\mathrm{ad}})$. This exceeds $p^*_0$ if and only if $p^{\mathrm{ad}}>p^*_0$, that is, if and only if $\thb_1<\thb_0$. The function $\theta\mapsto\gamma\theta-A_1-\delta\Lambda(\tau_1,\theta)$ is strictly increasing, as in the proof of Proposition~\ref{prop:standard}, and vanishes at $\thb_1$, so that $\thb_1<\thb_0$ if and only if $\gamma\thb_0>A_1+\delta\Lambda(\tau_1,\thb_0)$. Since $\gamma\thb_0=A_0+\delta\Lambda(\tau_0,\thb_0)$ by~\eqref{eq:fixedpoint} and $A_1-A_0=(\beta_1-\beta_0)(a-\mu)$, this is~\eqref{eq:ratiopath}. By the previous step it is also the condition under which the higher share of AI lowers the value of the firm. Moreover, by the proof of Proposition~\ref{prop:value} the standard is strictly increasing in the share of AI wherever~\eqref{eq:marginal} holds, that is, wherever $a-\mu>\delta\gamma\phi((\thb-\mu)/\tau)(-\mathrm{d}\tau/\mathrm{d}\beta)$, and $-\mathrm{d}\tau/\mathrm{d}\beta$ is increasing in the share, so that $\thb_1>\thb_0$ whenever $a-\mu\ge\delta\gamma\phi(0)(-\mathrm{d}\tau/\mathrm{d}\beta)$ at the share $\beta_1$. From period $1$ onward every pool is screened with precision $\tau_1$ and a fraction $p^*_1$ of it is promoted, so that the pool follows $x_{t+1}=1-p^*_1x_t$ and converges to $1/(1+p^*_1)$, and the ratio $p^*_1x_t/(1-p^*_1x_t)$ converges to $p^*_1$. If $\gamma\mu\le a$, the promotion rate is strictly decreasing in the share of AI by part (iii) of Proposition~\ref{prop:shape}, because the right-hand side of~\eqref{eq:ratio} is then not positive, so that $p^*_1<p^*_0$.

(ii) Let $x_0=1/(1+p^*_0)$ denote the pool before adoption, $F_0$ the distribution $N(\mu,\tau_0^2)$ of its posterior means, $z_0\equiv(\thb_0-\mu)/\tau_0$ and $\hat z\equiv(\thb_1-\mu)/\tau_0$. Before adoption the firm hires $1-p^*_0x_0=x_0$ young workers and promotes the workers above $\thb_0$. In the adoption period it promotes those above $\thb_1$ and therefore hires $x_0+x_0[F_0(\thb_1)-F_0(\thb_0)]$ young workers, each of whom produces $A_1$. The difference between profit in the adoption period and profit before adoption is therefore
\[
x_0\Bigl[A_1-A_0-\int_{\thb_0}^{\thb_1}(\gamma\theta-A_1)\,\mathrm{d}F_0(\theta)\Bigr].
\]
If $\thb_1\le\thb_0$, the integral is not positive, because $\gamma\theta\ge\gamma\thb_1=A_1+\delta\Lambda_1>A_1$ between the two standards. Suppose that $\thb_1>\thb_0$. By~\eqref{eq:fixedpoint}, the integrand is at most $\gamma\thb_1-A_1=\delta\gamma\tau_1\ell(z_1)$, where $z_1\equiv(\thb_1-\mu)/\tau_1$, so that the integral is at most $\delta\gamma\tau_1\ell(z_1)[\Phi(\hat z)-\Phi(z_0)]$. Since $\Lambda$ is decreasing in the standard by~\eqref{eq:lfacts} and increasing in the precision of screening by the proof of Proposition~\ref{prop:value}, $\Lambda_1<\Lambda_0$ and $\gamma\tau_0(\hat z-z_0)=\gamma(\thb_1-\thb_0)=A_1-A_0-\delta(\Lambda_0-\Lambda_1)<A_1-A_0$. If $\hat z\ge0$, then $z_1\ge0$, $\ell(z_1)\le\ell(0)=\phi(0)$ by~\eqref{eq:lfacts}, and $\Phi(\hat z)-\Phi(z_0)\le\phi(0)(\hat z-z_0)$, so that the integral is less than $\delta\phi(0)^2(A_1-A_0)$. If $\hat z<0$, then $\Phi(\hat z)-\Phi(z_0)\le\phi(\hat z)(\hat z-z_0)$ and, using $\ell(z)=\ell(-z)-z$ and $\tau_1z_1=\tau_0\hat z$, $\tau_1\ell(z_1)\le\tau_0|\hat z|+\tau_1\phi(0)$, so that the integral is less than $\delta[|\hat z|\phi(\hat z)+\phi(0)^2](A_1-A_0)\le\delta[\phi(1)+\phi(0)^2](A_1-A_0)$. In both cases it is less than $A_1-A_0$, because $\phi(1)+\phi(0)^2<1/2$. Hence profit is higher in the adoption period than before adoption.

By (i), the pool converges to $1/(1+p^*_1)$ from period $1$ onward, so that profit converges to long-run profit at the share $\beta_1$. By the proof of Proposition~\ref{prop:value}, long-run profit at the share $\beta_j$ is $\gamma\thb_j+(1-\delta)\Lambda_j/(1+p^*_j)$, which gives~\eqref{eq:profitpath}, and it is increasing in the share of AI if and only if~\eqref{eq:longrun} holds. Finally, as $\beta_1\to1$ we have $A_1\to a$ and $\tau_1\to0$, and since $\Lambda=\gamma\E[(\that-\thb)^+]$ in~\eqref{eq:fixedpoint} converges to $\gamma(\mu-\thb)^+$ as $\tau\to0$, the standard $\thb_1$ converges to the solution of $\gamma\thb=a+\delta\gamma(\mu-\thb)^+$. If $a\ge\gamma\mu$, this solution is $a/\gamma\ge\mu$, so that $\Lambda_1\to0$ and long-run profit converges to $a$. If $a<\gamma\mu$, it is $(a+\delta\gamma\mu)/[\gamma(1+\delta)]<\mu$, so that $p^*_1\to1$ and $\Lambda_1\to(\gamma\mu-a)/(1+\delta)$, and long-run profit converges to $(a+\delta\gamma\mu)/(1+\delta)+(1-\delta)(\gamma\mu-a)/[2(1+\delta)]=(a+\gamma\mu)/2$. In both cases the limit is $\max\{a,(a+\gamma\mu)/2\}$.
\end{proof}

\section{Online Appendix: Human Capital}\label{sec:hcapp}
\setcounter{proposition}{0}\renewcommand{\theproposition}{D.\arabic{proposition}}\def\theHproposition{D.\arabic{proposition}}
\setcounter{equation}{0}\renewcommand{\theequation}{D.\arabic{equation}}\def\theHequation{D.\arabic{equation}}
\setcounter{figure}{0}\renewcommand{\thefigure}{D.\arabic{figure}}\def\theHfigure{D.\arabic{figure}}

This appendix states and proves the results on human capital that Section~\ref{sec:hc} describes.

\subsection{Human capital investment}

A young worker chooses an investment $e\ge0$ at cost $ce^2/2$, and her ability is $\theta=\theta_0+e$, where $\theta_0\sim N(\mu_0,\sigma_\theta^2)$ is unknown to everyone. The firm does not observe investment. A worker who is promoted enjoys a rent $\Delta>0$ relative to one who leaves. We take $\Delta$ as given and as a private benefit that is not a cost to the firm, such as the value of the position in the outside labor market. Her pay in the lower tier is fixed, so that promotion is her only reason to invest.\footnote{If lower-tier pay included a piece rate on output, the marginal return to investment would include an additional term proportional to $1-\beta$, which also falls with AI.} Let $\eta\equiv\Delta/(c\sigma_\theta^2)$ measure how strongly investment responds to incentives. We assume that $\mu_0>0$, that $\eta\phi(1)<1$, and that $\gamma\ge1-\beta$ for every share $\beta$ that we consider: investment is not too responsive, and ability matters at least as much in the upper tier as in the lower tier. We also continue to assume that the technology outperforms the average worker, whose ability is now $\mu_0+e^*$.

In a symmetric equilibrium all workers choose the same $e^*$, the firm anticipates it, and average ability is $\mu=\mu_0+e^*$. As in models of career concerns, each worker invests in order to shift the firm's belief about her, although in equilibrium the firm is not fooled.

Suppose that the firm promotes a fraction $p$ of each cohort. A worker invests until the marginal cost of investment equals the marginal increase in her chance of promotion, and in the unique symmetric equilibrium
\begin{equation}\label{eq:e}
e^*=\eta\,\tau\phi(z_p).
\end{equation}
Investment thus depends on two things. It is proportional to the precision of screening $\tau$, because promotion responds less to ability when output says less about it. And it depends on the promotion rate through the density of workers at the standard: promotion is most contested, and investment highest, when half of each cohort is promoted. The return to investment is proportional to $\tau\phi(z_p)$, which is the gain in total managerial ability from selection, $pQ-p\mu$. This is not a coincidence. Both terms measure how strongly promotion decisions respond to differences between workers: for the firm this is the gain from selecting, and for the worker it is the chance that a marginal improvement makes the difference. \citet{cetemen2026market} obtain underinvestment in skill through a different channel, the purchase of AI output in a signaling market.

We now embed investment in the dynamic model of Section~\ref{sec:add}. The firm cannot commit to its future promotion decisions. In each period it promotes workers according to the standard that is optimal at that point, taking their ability as given, and each cohort invests in anticipation of the standard that it will face. A \emph{stationary equilibrium} is a standard $\thb$ and an investment $e^*$ such that the standard is optimal for the firm when every cohort invests $e^*$, and $e^*$ is optimal for workers who expect to face the standard $\thb$. We restrict attention to stationary equilibria.\footnote{With exogenous ability the standard is the same in every period on any equilibrium path. With investment this need not be so, because the value of hiring a cohort depends on how much it invests, and hence on the standard that it expects. When investment is very responsive, there are parameters that satisfy our assumptions for which the standard can also alternate between a high and a low level.}

\begin{proposition}[Investment]\label{prop:hceq}
\begin{enumerate}
\item[(i)] Equilibrium: there is a unique stationary equilibrium. Its standard $\thb$ and investment $e^*$ are the unique solution to
\begin{equation}\label{eq:fixedpointhc}
\gamma\thb=A+\delta\Lambda\qquad\text{and}\qquad e^*=\eta\,\tau\,\phi\!\left(\frac{\thb-\mu}{\tau}\right),
\end{equation}
where $A$ and $\Lambda$ are as in Proposition~\ref{prop:standard} for workers of average ability $\mu=\mu_0+e^*$, that is, $A=\beta a+(1-\beta)\mu$ and $\Lambda=\gamma\tau\ell((\thb-\mu)/\tau)$. The promotion rate is $p^*=1-\Phi((\thb-\mu)/\tau)$, and the value of a firm with no inherited pool is $\gamma\thb/(1-\delta)$.
\item[(ii)] Investment: an AI improvement lowers investment if and only if
\begin{equation}\label{eq:investbeta}
(a-\mu)\,\frac{\mu-\thb}{\tau}\;<\;\gamma\Bigl(-\frac{\mathrm{d}\tau}{\mathrm{d}\beta}\Bigr)k,
\end{equation}
where $k>0$ is given in the proof. In particular, an AI improvement lowers investment whenever the firm promotes at most half of its workers.
\item[(iii)] Value of the firm: an AI improvement raises the standard, and with it the value of a firm with no inherited pool, if and only if
\begin{equation}\label{eq:marginalhc}
a-\mu\;>\;\Bigl(-\frac{\mathrm{d}\tau}{\mathrm{d}\beta}\Bigr)\Bigl[\delta\gamma\,\phi\!\left(\frac{\thb-\mu}{\tau}\right)+(1-\beta+\delta\gamma p^*)\,\varepsilon\Bigr],
\end{equation}
where $\varepsilon>0$, given in the proof, is the rate at which investment rises with the precision of screening at a given standard.
\end{enumerate}
\end{proposition}

The first condition in~\eqref{eq:fixedpointhc} is the promotion standard of Proposition~\ref{prop:standard}: a manager at the standard produces the total value of a position filled by a young worker, who is now of average ability $\mu_0+e^*$. The second is the investment~\eqref{eq:e} of workers who expect to face that standard. Investment raises the ability of the whole cohort, and a unit of ability is worth $\gamma$ in the upper tier and $1-\beta$ in the lower tier. When $\gamma>1-\beta$ a cohort that has invested is worth more at the top, and the firm promotes more of it. As before, the standard measures the value of the firm.

Part (ii) says when AI lowers investment. There are two effects. First, weaker screening lowers the return to investment at any standard, because promotion responds less to ability. Second, AI changes the standard, and with it how contested promotion is. Since investment is highest when half of each cohort is promoted, the second effect lowers investment further when AI moves the promotion rate away from one half, and it works against the first when AI moves the promotion rate toward one half. The proposition shows that the second effect never outweighs the first in a firm that promotes at most half of its workers. Investment can rise only in a firm that promotes more than half of them, where the left-hand side of~\eqref{eq:investbeta} is positive, and only if the gain in worker output is large: AI then makes the firm so much more selective that promotion, which was close to automatic, becomes contested.

Part (iii) is the counterpart of part (i) of Proposition~\ref{prop:value}. The first term in the square brackets is the loss in option value, as when ability is exogenous. The second is the additional downside. At a given standard, a cohort that works with more AI invests less, and each unit of ability that it fails to acquire would have added $1-\beta$ to the output of the lower tier and, for the workers who are promoted, $\gamma$ to the output of the upper tier one period later. Investment thus raises the bar: an AI improvement that would raise the value of the firm if ability were exogenous may lower it.

In Figure~\ref{fig:sharehc} and in the figure below we set $\eta=0.8$ and $\mu_0\approx0.15$, so that average ability at $\beta=0.5$ is the same as when ability is exogenous. Figure~\ref{fig:commit} uses a firm that promotes few of its workers and whose workers respond more strongly to incentives: $a=10$, $\eta=3$ and $\mu_0=0.15$, with $\sigma_\theta$, $\sigma_\varepsilon$ and $\gamma$ as in Figure~\ref{fig:sharehc} and $\delta\to1$.

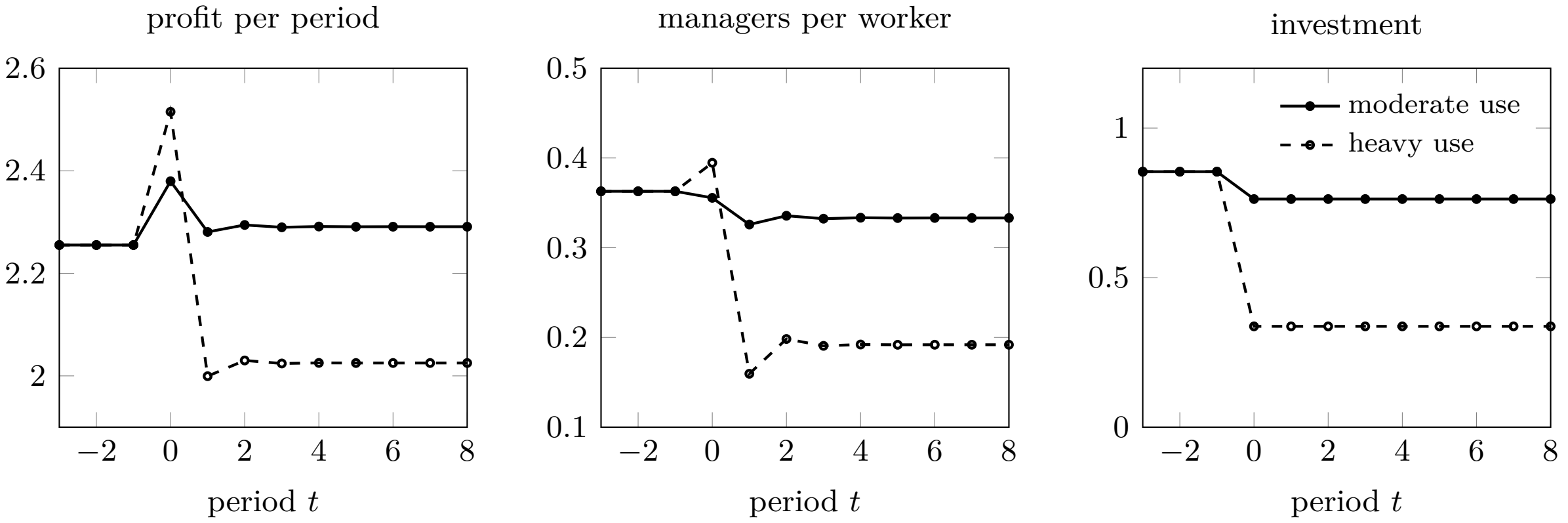
\begin{figure}[!htb]
\centering
\begin{tikzpicture}
\begin{groupplot}[
  group style={group size=3 by 1, horizontal sep=1.35cm},
  width=0.345\textwidth, height=5.2cm,
  xlabel={period $t$}, xmin=-3, xmax=8, xtick={-2,0,2,4,6,8},
  tick label style={font=\footnotesize}, label style={font=\footnotesize}, title style={font=\footnotesize},
  legend style={font=\scriptsize, draw=none, fill=none, legend cell align=left},
]
\nextgroupplot[title={profit per period}, ymin=1.9, ymax=2.6]
\addplot[thick, mark=*, mark size=1pt] table[x=t,y=piG]{\dattransitionhc};
\addplot[thick, dashed, mark=o, mark size=1pt, mark options={solid}] table[x=t,y=piL]{\dattransitionhc};
\nextgroupplot[title={managers per worker}, ymin=0.1, ymax=0.5]
\addplot[thick, mark=*, mark size=1pt] table[x=t,y=rG]{\dattransitionhc};
\addplot[thick, dashed, mark=o, mark size=1pt, mark options={solid}] table[x=t,y=rL]{\dattransitionhc};
\nextgroupplot[title={investment}, ymin=0, ymax=1.2, legend pos=north east]
\addplot[thick, mark=*, mark size=1pt] table[x=t,y=eG]{\dattransitionhc};
\addlegendentry{moderate use}
\addplot[thick, dashed, mark=o, mark size=1pt, mark options={solid}] table[x=t,y=eL]{\dattransitionhc};
\addlegendentry{heavy use}
\end{groupplot}
\end{tikzpicture}
\caption{Transition with investment after the share of AI rises in period $0$. Technologies as in Figure~\ref{fig:transition}, with investment as in Figure~\ref{fig:sharehc}.}
\label{fig:transitionhc}
\end{figure}

Investment also changes the transition. Figure~\ref{fig:transitionhc} repeats the two examples of Figure~\ref{fig:transition} for the firm with investment of Figure~\ref{fig:sharehc}, which is in the same position before adoption as when ability is exogenous. The managers of the adoption period come from a cohort that was screened before the change and that also invested before the change. Later managers are selected less precisely, and from a cohort that has invested less. The timing of the two losses differs across tiers. The fall in investment is immediate, since the first cohort to work with AI already invests less. In the lower tier it is offset, in our examples, by the productivity of AI. In the upper tier it appears one period later, together with the loss of screening. With moderate use, investment falls by 11 percent in the adoption period itself. Profit rises by 5.5 percent in that period and then settles at a gain of 1.6 percent, less than half of the long-run gain of 3.6 percent when ability is exogenous. With heavy use, investment falls by about 60 percent. Profit rises by 12 percent in the adoption period and then falls to 10 percent below its initial level, instead of 4 percent below when ability is exogenous. The ratio of managers to workers follows the same pattern as in Figure~\ref{fig:transition} but moves further: with heavy use it rises from $0.36$ to $0.39$ in the adoption period and then falls to $0.19$.

\subsection{Promotion as commitment}

The equilibrium of Proposition~\ref{prop:hceq} is not what the firm would choose if it could commit to a promotion rate, because the shape of the hierarchy is itself an incentive instrument. Consider the limit $\delta\to1$, in which the firm maximizes steady-state profit $\Pi(p)=[\beta a+(1-\beta)\mu(p)+\gamma(p\mu(p)+\tau\phi(z_p))]/(1+p)$, where $\mu(p)=\mu_0+e^*(p)$ is average ability when a fraction $p$ of each cohort is promoted, with $e^*(p)$ given by~\eqref{eq:e}. Let $p^n$ denote the promotion rate in the equilibrium without commitment.

\begin{proposition}[Promotion as commitment]\label{prop:commit}
At the no-commitment promotion rate $p^n$, the derivative of steady-state profit with respect to the promotion rate is $[(1-\beta+\gamma p^n)/(1+p^n)]\,\eta\tau z_{p^n}$, which has the sign of $1/2-p^n$. A firm that promotes fewer than half of its workers gains from committing to promote more, and every promotion rate that maximizes its steady-state profit is higher than $p^n$.
\end{proposition}

This is a hold-up problem: investment is sunk when the firm decides whom to promote, and when promotions are scarce the firm would like to promise a more generous promotion policy than it will find optimal once workers have invested. The marginal gain from such a promise is proportional to $\tau z_{p^n}$. AI lowers $\tau$, which weakens the incentive role of promotions, and it raises $z_{p^n}$ where it makes the firm more selective, which makes each additional promotion matter more. Figure~\ref{fig:commit} in the main text shows that either force can dominate. We leave for future work the case in which the firm pays the rent $\Delta$ and chooses it jointly with the promotion rate.

\subsection{Proofs}

We use the notation of Appendix~\ref{sec:proofs}.

\begin{proof}[Derivation of~\eqref{eq:e}]
Let $s\equiv(y-\beta a)/(1-\beta)$ denote the signal and $\sigma_s^2\equiv\sigma_\theta^2+\sigma_\varepsilon^2/(1-\beta)^2$ its variance, so that $\tau=\sigma_\theta^2/\sigma_s$ by~\eqref{eq:tau}. Since $\sigma_s>\sigma_\theta$, the assumption $\eta\phi(1)<1$ implies $c>\Delta\phi(1)/\sigma_s^2$. Let the firm conjecture investment $e^*$ and promote workers whose signal exceeds $\hat s$, where $1-\Phi((\hat s-\mu_0-e^*)/\sigma_s)=p$. A worker who invests $e$ is promoted with probability $1-\Phi((\hat s-\mu_0-e)/\sigma_s)$, and her payoff is $\Delta[1-\Phi((\hat s-\mu_0-e)/\sigma_s)]-ce^2/2$. Its second derivative is $\Delta u\phi(u)/\sigma_s^2-c$ with $u=(\hat s-\mu_0-e)/\sigma_s$, which is negative because $u\phi(u)\le\phi(1)$ and $c>\Delta\phi(1)/\sigma_s^2$. The first-order condition at $e=e^*$ is $ce^*=\Delta\phi(z_p)/\sigma_s$. Since $1/\sigma_s=\tau/\sigma_\theta^2$, this gives~\eqref{eq:e}, and $\phi(z_p)$ is maximized at $z_p=0$, that is, at $p=1/2$.
\end{proof}

\begin{proof}[Proof of Proposition~\ref{prop:hceq}]
(i) Suppose that every cohort invests $e$, so that posterior means in a cohort are distributed $N(\mu_0+e,\tau^2)$ and a young worker produces $\beta a+(1-\beta)(\mu_0+e)$ on average. The proof of Proposition~\ref{prop:standard} applies with $\mu_0+e$ in place of $\mu$: the firm promotes a worker if and only if her posterior mean exceeds $\thb$, where
\begin{equation}\label{eq:standardhc}
\gamma\thb=\beta a+(1-\beta)(\mu_0+e)+\delta\gamma\tau\ell(z),\qquad z\equiv\frac{\thb-\mu_0-e}{\tau},
\end{equation}
and the value of a firm with no inherited pool is $\gamma\thb/(1-\delta)$. By~\eqref{eq:e}, workers who expect a promotion rate $1-\Phi(z)$ invest $e=\eta\tau\phi(z)$. Substituting $\thb=\mu_0+e+\tau z$ and $e=\eta\tau\phi(z)$ into~\eqref{eq:standardhc}, and using the function $\Psi_\delta(z)=z-\delta\ell(z)$ of the proof of Proposition~\ref{prop:shape}, we obtain
\begin{equation}\label{eq:zhc}
\Psi_\delta(z)+\Bigl(1-\frac{1-\beta}{\gamma}\Bigr)\eta\phi(z)=\frac{\beta a+(1-\beta)\mu_0-\gamma\mu_0}{\gamma\tau}.
\end{equation}
By~\eqref{eq:lfacts}, the derivative of the left-hand side is $1+\delta[1-\Phi(z)]-[1-(1-\beta)/\gamma]\eta z\phi(z)\ge1-\eta\phi(1)>0$, because $0\le1-(1-\beta)/\gamma<1$ and $z\phi(z)\le\phi(1)$. The left-hand side ranges over the real line, so the solution $z^*$ is unique, and it determines $e^*$ and $\thb$. Hence~\eqref{eq:fixedpointhc} has a unique solution.

(ii) Let $F(z)$ denote the left-hand side of~\eqref{eq:zhc} and $\kappa_0$ its right-hand side, so that $F(z^*)=\kappa_0$ and $F'(z^*)>0$. Differentiating with respect to $\beta$, and using $\partial F/\partial\beta=\eta\phi(z^*)/\gamma=e^*/(\gamma\tau)$ and $\mathrm{d}\kappa_0/\mathrm{d}\beta=(a-\mu_0)/(\gamma\tau)+\kappa_0(-\mathrm{d}\tau/\mathrm{d}\beta)/\tau$, we obtain
\[
\tau F'(z^*)\,\frac{\mathrm{d}z^*}{\mathrm{d}\beta}=\frac{a-\mu}{\gamma}+\kappa_0\Bigl(-\frac{\mathrm{d}\tau}{\mathrm{d}\beta}\Bigr).
\]
Since $e^*=\eta\tau\phi(z^*)$ and $\phi'(z)=-z\phi(z)$, we have $\mathrm{d}e^*/\mathrm{d}\beta=-\eta\phi(z^*)[(-\mathrm{d}\tau/\mathrm{d}\beta)+\tau z^*\,\mathrm{d}z^*/\mathrm{d}\beta]$, which is negative if and only if
\[
\Bigl(-\frac{\mathrm{d}\tau}{\mathrm{d}\beta}\Bigr)\bigl[F'(z^*)+z^*F(z^*)\bigr]+z^*\,\frac{a-\mu}{\gamma}>0.
\]
The terms in $\eta$ cancel in $F'(z)+zF(z)=1+\delta[1-\Phi(z)]+z\Psi_\delta(z)$, which equals
\[
k(z)\equiv1+z^2+\delta\bigl\{[1-\Phi(z)](1+z^2)-z\phi(z)\bigr\}.
\]
The term in braces is positive: this is immediate if $z\le0$, and for $z>0$ it is a rearrangement of~\eqref{eq:gordon}. Hence $k(z)>0$, and since $z^*=(\thb-\mu)/\tau$ the condition is~\eqref{eq:investbeta} with $k=k(z^*)$. If the firm promotes at most half of its workers, then $z^*\ge0$, the left-hand side of~\eqref{eq:investbeta} is not positive, and the condition holds.

(iii) Fix the standard $\theta$ that a cohort expects to face. Its investment $e(\theta,\tau)$ solves $e=\eta\tau\phi(z)$ with $z=(\theta-\mu_0-e)/\tau$, and the solution is unique because the derivative of $e-\eta\tau\phi(z)$ with respect to $e$ is $1-\eta z\phi(z)\ge1-\eta\phi(1)>0$. Differentiating, $\partial e/\partial\theta=-\eta z\phi(z)/[1-\eta z\phi(z)]<1$ and
\[
\frac{\partial e}{\partial\tau}=\varepsilon\equiv\frac{\eta\phi(z)(1+z^2)}{1-\eta z\phi(z)}>0.
\]
The equilibrium standard solves~\eqref{eq:standardhc} with $e=e(\thb,\tau)$. By~\eqref{eq:lfacts}, the derivatives of $\tau\ell((\thb-\mu_0-e)/\tau)$ with respect to $\tau$, $\thb$ and $e$ are $\phi(z)$, $-p^*$ and $p^*$. Differentiating with respect to $\beta$ therefore gives
\[
\Bigl[\gamma(1+\delta p^*)-(1-\beta+\delta\gamma p^*)\frac{\partial e}{\partial\theta}\Bigr]\frac{\mathrm{d}\thb}{\mathrm{d}\beta}=a-\mu-\Bigl(-\frac{\mathrm{d}\tau}{\mathrm{d}\beta}\Bigr)\bigl[\delta\gamma\phi(z^*)+(1-\beta+\delta\gamma p^*)\varepsilon\bigr].
\]
The term in square brackets on the left is positive: this is immediate if $\partial e/\partial\theta\le0$, and otherwise it exceeds $\gamma(1+\delta p^*)-(1-\beta+\delta\gamma p^*)=\gamma-(1-\beta)\ge0$ because $\partial e/\partial\theta<1$ and $\gamma\ge1-\beta$ by assumption. This gives~\eqref{eq:marginalhc}.
\end{proof}

\begin{proof}[Proof of Proposition~\ref{prop:commit}]
Write $\Pi(p)=\pi(p,\mu(p))$ with $\pi(p,\mu)\equiv[\beta a+(1-\beta)\mu+\gamma(p\mu+\tau\phi(z_p))]/(1+p)$. By Propositions~\ref{prop:standard} and~\ref{prop:hceq} with $\delta\to1$, a firm that takes $\mu$ as given chooses $p$ to maximize $\pi(p,\mu)$, so $\pi_p(p^n,\mu(p^n))=0$. Hence $\Pi'(p^n)=\pi_\mu\,\mu'(p^n)$, where $\pi_\mu=(1-\beta+\gamma p^n)/(1+p^n)>0$ and, by~\eqref{eq:e}, $\mu'(p)=\eta\tau z_p$, which has the sign of $1/2-p$. Suppose that $p^n<1/2$. For every $p<p^n$ we have $\phi(z_p)<\phi(z_{p^n})$ and hence $\mu(p)<\mu(p^n)$ by~\eqref{eq:e}. Since $\pi$ is strictly increasing in $\mu$ and $p^n$ maximizes $\pi(p,\mu(p^n))$ over $p$, we obtain $\Pi(p)<\pi(p,\mu(p^n))\le\Pi(p^n)$. Since $\Pi$ is continuous on $[0,1]$ and $\Pi'(p^n)>0$, every promotion rate that maximizes $\Pi$ exceeds $p^n$.
\end{proof}

\end{document}